\documentclass[final,3p,times]{elsarticle}

\usepackage{amssymb}
\usepackage{amsmath}
\usepackage{url}
\usepackage{booktabs}
\usepackage{graphicx}     
\usepackage{pifont}       
\usepackage[table]{xcolor}
\newcommand{\cmark}{\textcolor{teal}{\ding{51}}}                 
\newcommand{\pmark}{\textcolor{teal!60}{\ding{119}}}             
\usepackage{tikz}
\usetikzlibrary{positioning,arrows.meta}
\usepackage{multirow}

\journal{Sustainable Computing: Informatics and Systems}

\begin{document}

\begin{frontmatter}



\title{Estimating the Energy of LLM Inference Services on Unmeasured GPUs} 


\author[1]{Mauricio {Fadel Argerich}}
\ead{mauricio.fadel@alumnos.upm.es}

\affiliation[1]{organization={Universidad Politécnica de Madrid},
            addressline={C. de los Ciruelos}, 
            city={Boadilla del Monte},
            postcode={28660}, 
            state={Madrid},
            country={Spain}}

\author[2]{Jonathan Fürst}
\ead{fues@zhaw.ch}

\affiliation[2]{organization={Zurich University of Applied Sciences, Switzerland},
            addressline={Gertrudstrasse 15}, 
            city={Winterthur},
            postcode={8400}, 
            state={Zurich},
            country={Switzerland}}

\author[1]{Marta Patiño-Martínez}
\ead{mpatino@fi.upm.es}
\fntext[1]{}

\begin{abstract}
The energy consumption of a self-hosted large language model (LLM) service depends on its GPU and its load: when requests arrive sporadically, the idle power of the GPU, not the work per request, sets its overall energy consumption. Estimating it today requires measuring every candidate GPU at that load. We present WattGPU+, which predicts the mean power draw, inter-token latency (ITL), and serving capacity of LLM inference on unseen GPUs from public specifications. Analytical adjustments carry the predictions to any request rate, batch size, and prompt and output length, and a service estimator turns them into energy and emissions estimates of a service, in line with ITU-T L.1801, and into an efficiency ranking of GPUs. On 60 LLMs and 8 GPUs, it predicts the mean power of unseen GPUs with a 15.4\% median error and their ITL with 7.9\%. 
On semi-synthetic services that replay a week of production request rates from Azure, with reference energy from measured tests, WattGPU+ estimates the weekly energy with an 11.0\% median error, about three times lower than any baseline. For GPU selection under ITL limits, it picks the most energy-efficient GPU in 78\% of the cases, on par with the best analytical baseline, exceeding the limit in 0.5\% of the time against 5.7\%.
\end{abstract}


\end{frontmatter}



\section{Introduction}
As the use of AI, and in particular Large Language Models (LLMs), by consumers and enterprises rapidly grows, so does its energy footprint: the International Energy Agency expects data center consumption to more than double in the period from 2024 to 2030~\cite{iea2025energyai}, mainly driven by AI workloads. This new demand from data centers is a significant near-term driver of growth for natural gas-fired and coal-fired energy generation -- almost doubling the associated CO$_2$ emissions in the same period~\cite{iea2025energyai} and undermining progress toward meeting the Paris Agreement and UN Agenda 2030 Net Zero targets.

Reportedly, 88\% of organizations have adopted AI~\cite{sajadieh2026artificial}, with almost 9 in 10 of those accessing it through proprietary APIs of Anthropic, OpenAI, and Google~\cite{chan2026llmstats}. However, current geopolitical tensions and concerns around data privacy, sovereignty, increasing costs, and regulatory compliance are pushing enterprises to deploy their own self-hosted LLMs~\cite{walser2026right}. While each of these individual, small- to medium-scale deployments draw considerably less energy than those of hyperscalers, their combined energy footprint will rapidly escalate as enterprises cover their AI usage with self-hosted solutions. To make matters worse, recent studies indicate that these deployments remain poorly optimized, as even production systems of industry leaders maintain GPUs in execution-idle states 14--76\% of the time, consuming 7--65\% of total energy idling~\cite{lei2026energy}. As these data show, large energy savings can be achieved by optimizing these deployments.

\begin{figure}[htbp]
  \centering
\includegraphics[width=0.75\linewidth]{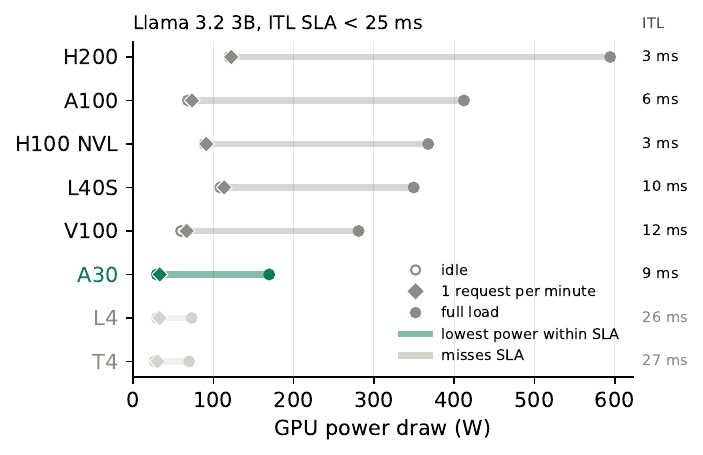}
  \caption{Power draw spread and ITL for multiple GPUs running Llama 3.2 3B under a low load scenario. For a Service Level Agreement (SLA) of a mean ITL $<25$ms, it is possible to reduce GPU power draw by 63\% by choosing an A30 instead of an H100.}
  \label{fig:gpu-spread}
\end{figure}

A critical lever for optimizing energy consumption in LLM inference is optimal GPU selection. GPUs dominate the energy consumption of LLM inference~\cite{theodorou2024energy}, and optimal LLM-GPU matching yields substantial efficiency gains. For instance, deploying a medium-sized model like Llama 3.2 3B on an NVIDIA A30 can reduce power draw by up to 63\% in low-load scenarios compared to an H100 (a common high-end GPU), as illustrated in Figure~\ref{fig:gpu-spread}. However, identifying these optimal deployment configurations currently requires exhaustive manual profiling of multiple candidate LLM-GPU combinations. This profiling process is prohibitively expensive: it demands physical access to diverse hardware, specialized expertise, and significant economic resources---luxuries that most small- and medium-scale enterprises lack. 

In earlier work, we introduced WattGPU~\cite{argerich2026wattgpu}, to reduce this effort from potentially hundreds of GPU-hours of profiling to seconds of inference on a CPU by predicting inference power draw and inter-token latency for unseen LLM-GPU pairs from public data. WattGPU covered dense 16-bit LLMs for server scenarios at two fixed request rates and for offline scenarios. In this paper, we introduce WattGPU+ with wider LLM coverage and build on it to accurately estimate the energy and emissions of online LLM services in line with ITU-T L.1801~\cite{itu-l1801}, as well as to choose the most efficient GPU for them to run on. \textit{WattGPU+ needs no measurements of the target-GPUs to provide estimates and becomes more accurate as more data is available.} 

WattGPU+ rests on one observation: a GPU serving an online LLM is either idle, waiting for requests, or busy, generating tokens, and the share of time it spends in each state depends on the request load and significantly impacts the overall energy consumption. A GPU that is efficient when busy can therefore waste energy when the load is low, and the most efficient GPU for an LLM changes with the load of the service. WattGPU+ works in three steps: (i) learned models predict power, ITL, and throughput on GPUs that were never measured from public specifications, (ii) a simple queueing model carries these predictions from the two request rates in the training data to any request rate, up to the serving capacity of the GPU, and (iii) a service estimator combines the predictions with the request rates of a service over time to estimate its energy and emissions on each candidate GPU, selecting the GPU with the lowest energy that meets a latency target.

Our main contributions are:

\begin{enumerate}
    \item \emph{Predictors of server power and latency for LLMs on unmeasured GPUs.} We extend WattGPU to Mixture-of-Experts (MoE) and quantized models and improve its accuracy with the tabular foundation model TabPFN~\cite{grinsztajn2026tabpfn}. On 60 LLMs and 8 GPUs, the predictors estimate the server power of unseen GPUs across two loads with a median absolute percentage error (MdAPE) of 15.4\% (against 23.7\% of the best baseline) and their ITL with an MdAPE of 7.9\% (against 11.9--33.3\% of baselines).
    \item \emph{Load analysis and adjustments to any request rate, batch size, and prompt and output length.} Load tests on 7 GPUs show that the most energy-efficient GPU for an LLM changes with the request load. A queueing-based adjustment carries the predictions to any request rate, lowering the power MdAPE on unseen GPUs from 36\% to 7.4\% up to 240 requests per second, against 36.5\% for the state-of-the-art method GenZ~\cite{bambhaniya2024genz}. A second adjustment, based on Wilkins et al.~\cite{wilkins2024offline}, extends the predictions to fixed batch sizes and longer prompts and outputs, halving the error of GenZ on two GPUs of the ML.ENERGY benchmark that are not in our training data.
    \item \emph{Energy and emissions estimation and GPU selection for LLM services.} From the request rates of a service over time, which operators already log, WattGPU+ estimates the GPU energy and emissions of the service on each candidate GPU and picks the most efficient one. On semi-synthetic services that follow the request rates of one week of the Azure production LLM trace~\cite{stojkovic2025dynamollm}, it estimates the weekly energy on unseen GPUs with an MdAPE of 11\%, against 33--85\% for TDP-based estimates, GenZ, and EcoLogits~\cite{rince2025ecologits}. Under ITL limits of 10--40\,ms, it picks the most energy-efficient GPU in 78\% of the cases and exceeds the limit in 0.5\% of the minutes, against 76\% and 5.7\% for GenZ.
\end{enumerate}

The code and data needed to reproduce all results of this paper are available at \url{https://github.com/maufadel/wattgpuplus}.

The remainder of this paper is organized as follows. Section~\ref{sec:related} analyzes related work, its limitations, and shows the gap that our work addresses. Section~\ref{sec:background} introduces the metrics, the inference scenarios, and the dataset used throughout this work. Section~\ref{sec:method} presents our approach, describing the implementation of predictive models and analytical methods to extrapolate, and Section~\ref{sec:evaluation} presents their evaluation including a load sensitivity analysis, and evaluate its use for optimizing an LLM inference deployment using real workload traces. Section~\ref{sec:discussion} discusses limitations, current challenges, and promising future directions for our work. Finally, Section~\ref{sec:conclusion} summarizes our key findings.

\section{Related Work}
\label{sec:related}
In this section, we review and categorize related work into four categories: (1) energy measurement and benchmarking, (2) energy and emissions estimation, (3) performance models and simulators, and (4) deployment optimization for LLM inference. Table~\ref{tab:related} summarizes the literature review and how WattGPU+ compares to prior work.

\subsection{Energy Measurement and Benchmarking}
Several studies have measured and characterized the energy consumption and emissions of LLMs during training and inference~\cite{strubell2020energy,samsi2023words,argerich2024measuring, stuhlmann2025bench360, walser2026right}. In particular, efforts like MLPerf Power~\cite{tschand2025mlperf} and leaderboards such as AI Energy Score~\cite{aienergyscore-leaderboard} and ML.ENERGY~\cite{mlenergy-neuripsdb25} have emerged to provide guidance and energy-aware data about LLM inference, but they rely on power measurements or extensive profiling and provide data for specific systems, mostly high-end GPUs (e.g., NVIDIA H100 and B200).

Maliakel et al.~\cite{maliakel2025characterizing} measure and characterize how the energy and performance trade-offs of five different LLMs vary with load and GPU frequency scaling, achieving energy savings of up to 42\% by reducing the frequency during decode. TokenPowerBench~\cite{niu2026tokenpowerbench} introduced a benchmark that, based on light profiling, estimates the energy consumption of LLM inference; while it reduces the effort needed by prior approaches, it still requires access to the hardware and profiling. Lei et al.~\cite{lei2026energy} show that GPUs of production clusters spend a large share of their time and energy execution-idle. Our dataset, Watt Counts~\cite{argerich2026watt}, measures 50 LLMs on 10 GPUs; here we use the data related to the 8 server GPUs in Watt Counts and add data for 10 quantized models to train the WattGPU+ predictors.

\subsection{Energy and Emissions Estimation}
Fu et al.~\cite{fu2025llmco2} (LLMCO2) combine a graph neural network and roofline-based features of GPUs to model the energy consumption and carbon emissions of LLM inference, evaluating their approach on 17 LLMs and four GPUs. Wilkins et al.~\cite{wilkins2024offline} develop a workload-based model to predict the energy consumption of LLMs on multi-GPU NVIDIA A100 systems. LLMCarbon~\cite{faiz2024llmcarbon} and Vartziotis et al.~\cite{vartziotis2026tokens} derive the energy of inference analytically from the architecture of the LLM, without running it, but per batch or request, disregarding idle power. Shokoufa et al.~\cite{shokoufa2026hymell} (HYMELL) combine an analytical model with ML to predict latency and energy, evaluating on an NVIDIA H100. EcoLogits~\cite{rince2025ecologits} estimates the energy consumption and carbon emissions of LLMs with regressions fitted to ML.ENERGY measurements of NVIDIA H100 GPUs at high load, ignoring idle and transient power states; its estimate does not depend on the GPU. From a complementary angle, Krupp et al.~\cite{krupp2026taking} use inference time as a proxy to infer the utilized GPU and estimate energy for LLM APIs, where hardware is often unknown. Caravaca et al.~\cite{caravaca2025prompts} use ML to predict energy per prompt, but their validation is limited to a single unseen LLM and only known GPUs.
Apart from the analytical ones, which apply to any GPU but disregard idle power, these approaches leave generalization to unseen GPUs as an open question, and none addresses GPU selection.
The closest to our goal is Wilkins et al.~\cite{wilkins2026servers}, who generate the power trace of a service from its request arrivals, idle time included, and integrate it into energy. Their state models are fitted to measured traces of each combination of GPU and LLM, so they extend to new traffic but not to unseen GPUs or LLMs, and they do not address GPU selection. None of the works mentioned in this subsection estimates the power of a GPU that has not been measured at the load of a service.

\subsection{Performance Models and Simulators}
Analytical models predict latency and throughput from hardware specifications: LLM-Viewer~\cite{yuan2024llm} applies the roofline model~\cite{williams2009roofline} to the operators of an LLM, GenZ~\cite{bambhaniya2024genz} models prefill and decode at the operator level and adds a TDP-based power model of a busy GPU, and Patwari et al.~\cite{patwari2025forecasting} forecast latency analytically.
Imai et al.~\cite{imai2024predicting} correct a roofline estimate of token latency with ML-based regression on NVIDIA A100s for vLLM. Cao et al.~\cite{cao2025amali} (AMALI) model latency analytically from instruction traces of the LLM running on a GPU, and simulators (e.g., Vidur~\cite{agrawal2024vidur} for latency and its energy extension by \"Ozcan et al.~\cite{ozcan2025quantifying}) are useful tools to estimate latency and energy consumption, but they require profiling data of the target GPU and offer limited generalization to different LLMs.

LLM-Viewer, GenZ and Patwari et al.\ need no measurements, and we use the first two as baselines, but without measured efficiency factors they assume ideal hardware efficiency, and none of them models power under load.

\subsection{Deployment Optimization}
throttLL'eM~\cite{kakolyris2025throttll} throttles GPU frequency to save energy under latency targets, DynamoLLM~\cite{stojkovic2025dynamollm} reconfigures inference clusters for energy efficiency using the Azure production traces, M\'elange~\cite{griggs2024melange} chooses mixes of GPU types for a workload to reduce costs, EcoServe~\cite{li2025ecoserve} provisions heterogeneous GPUs to minimize carbon under latency targets, and LLM-Pilot~\cite{lazuka2024llmpilot} learns a predictor to recommend the most cost-effective hardware for a previously unseen LLM based on GPU profiling. EnerTune~\cite{sinha2026enertune} places models on shared GPUs and tunes their partition size, frequency and batch size to save energy under latency targets, using power and latency models fitted on profiles of each LLM on the target GPU. EnerInfer~\cite{zou2026enerinfer} predicts throughput and power for unseen LLMs on edge devices such as phones and development boards, leaving server GPUs out of scope. These systems rely on profiling of the GPUs they choose among; our work provides recommendations for GPUs that were not previously profiled.

Our prior work, WattGPU~\cite{argerich2026wattgpu}, introduced power-draw and ITL predictors evaluated on unseen server-grade GPUs from public specifications, for dense LLMs at two request rates. The gap that remains, and that this paper addresses, is estimating the energy and emissions of an online service over time on GPUs that have not been measured, and choosing among them: at any request rate, for current model architectures, with the serving capacity that determines how many GPUs the service needs, and evaluated on a production arrival pattern.

\begin{table}[ht]
\centering
\caption{Comparison of predictive and hardware-selection approaches for LLM inference (measurement-only benchmarks omitted). \cmark~= supported, \pmark~= partial: measured or looked up from a profile rather than predicted, not evaluated, or only through the batch size (load); an empty cell means not supported. ``Serv. energy (var. load, idle)’’ means the energy of a service over a period in which its request rate varies, including the idle time of the GPU(s). ``Unseen GPUs/LLMs'': \cmark~= predicts GPUs or LLMs that were never measured, from their specifications or with models trained on others, \pmark~= only in part (some held out, or needing recalibration or operator profiling). ``Deployment/trace eval.'': evaluated on a production arrival trace or on a real serving deployment. Emissions are omitted: every energy estimate gives them with the carbon intensity of the electricity (Equation~\eqref{eq:emissions}).}
\label{tab:related}
{\scriptsize%
\begin{tabular}{l *{10}{c}}
\toprule
 & \multicolumn{4}{c}{Estimates} & \multicolumn{4}{c}{Scope} & \multicolumn{2}{c}{Use} \\
\cmidrule(lr){2-5}\cmidrule(lr){6-9}\cmidrule(lr){10-11}
\textbf{Approach}
 & \rotatebox{90}{Power/energy per request}
 & \rotatebox{90}{Throughput / latency}
 & \rotatebox{90}{Serving capacity}
 & \rotatebox{90}{Serv. energy (var. load, idle)}
 & \rotatebox{90}{Load sensitivity}
 & \rotatebox{90}{Unseen LLMs}
 & \rotatebox{90}{Unseen GPUs}
 & \rotatebox{90}{MoE/quantized LLMs}
 & \rotatebox{90}{GPU selection}
 & \rotatebox{90}{Deployment/trace eval.} \\
\midrule
\multicolumn{11}{l}{\textit{Energy and emissions estimates}} \\
LLMCO2~\cite{fu2025llmco2} & \cmark &   &   &   & \pmark &   & \pmark & \cmark &   & \pmark \\
Wilkins et al. (2024)~\cite{wilkins2024offline} & \cmark & \pmark &   &   &   &   &   & \cmark &   &   \\
Wilkins et al. (2026)~\cite{wilkins2026servers} & \cmark & \pmark &   & \cmark & \cmark &   &   & \cmark &   & \cmark \\
EcoLogits~\cite{rince2025ecologits} & \cmark & \cmark &   &   &   & \cmark &   & \cmark &   &   \\
LLMCarbon~\cite{faiz2024llmcarbon} & \cmark & \pmark &   &   &   & \cmark & \cmark & \cmark &   &   \\
Caravaca et al.~\cite{caravaca2025prompts} & \cmark &   &   &   & \pmark & \cmark &   & \cmark &   &   \\
Vartziotis et al.~\cite{vartziotis2026tokens} & \cmark &   &   &   &   & \pmark &   &   &   &   \\
HYMELL~\cite{shokoufa2026hymell} & \cmark & \cmark &   &   & \pmark & \cmark &   & \cmark &   &   \\
\midrule
\multicolumn{11}{l}{\textit{Performance models and simulators}} \\
LLM-Viewer~\cite{yuan2024llm} &   & \cmark &   &   & \pmark & \cmark & \cmark & \cmark &   &   \\
GenZ~\cite{bambhaniya2024genz} & \pmark & \cmark &   &   & \pmark & \cmark & \cmark & \cmark &   &   \\
Patwari et al.~\cite{patwari2025forecasting} &   & \cmark &   &   &   & \cmark & \cmark & \cmark &   &   \\
AMALI~\cite{cao2025amali} &   & \cmark &   &   & \pmark &   & \pmark &   &   &   \\
Vidur (+E)~\cite{agrawal2024vidur,ozcan2025quantifying} & \cmark & \cmark & \pmark & \pmark & \cmark & \pmark &   &   & \cmark & \cmark \\
\midrule
\multicolumn{11}{l}{\textit{Deployment optimization}} \\
throttLL'eM~\cite{kakolyris2025throttll} & \pmark & \cmark & \pmark & \pmark & \pmark &   &   & \cmark &   & \cmark \\
DynamoLLM~\cite{stojkovic2025dynamollm} & \pmark & \pmark & \pmark & \pmark & \cmark &   &   & \pmark &   & \cmark \\
EcoServe~\cite{li2025ecoserve} & \pmark & \pmark & \pmark &   & \cmark &   &   & \cmark & \cmark & \cmark \\
EnerTune~\cite{sinha2026enertune} & \cmark & \cmark & \pmark & \pmark & \pmark & & & \cmark & & \cmark \\
M\'elange~\cite{griggs2024melange} &   & \pmark & \pmark &   & \cmark &   &   &   & \cmark & \cmark \\
LLM-Pilot~\cite{lazuka2024llmpilot} &   & \cmark & \pmark &   & \cmark & \cmark &   &   & \cmark & \pmark \\
EnerInfer~\cite{zou2026enerinfer} & \cmark & \cmark &   &   &   & \cmark &   & \cmark &   & \pmark \\
\midrule
WattGPU~\cite{argerich2026wattgpu} & \cmark & \cmark &   &   & \pmark & \cmark & \cmark &   & \pmark &   \\
\rowcolor{teal!12}
\textbf{WattGPU+ (ours)} & \cmark & \cmark & \cmark & \cmark & \cmark & \cmark & \cmark & \cmark & \cmark & \cmark \\
\bottomrule
\end{tabular}%
}
\end{table}
\section{Background}
\label{sec:background}
This section describes the characteristics of online LLM inference services and defines the metrics used throughout this work for energy consumption, capacity, latency, and emissions.

\subsection{Online LLM Services}
In online LLM services or server scenarios, user requests arrive intermittently and the system needs to process them as they arrive. The request load significantly impacts the GPU utilization rate and energy per token: a higher amount of requests arriving in a very short period of time can be processed with a higher batch size by vLLM~\cite{kwon2023efficient} than when requests infrequently arrive, thanks to the use of continuous batching; when no requests arrive, the system is idle, consuming power without generating any tokens. In this work, we model the arrival of requests as a Poisson process with rate $\lambda$ requests per second, a common assumption for independent users and the arrival process of the server scenario of MLPerf Inference~\cite{tschand2025mlperf}. The service runs on GPUs used exclusively for it around the clock, whether requests arrive or not, and in this paper each service runs on one GPU or on several identical GPUs that share its load.

\subsection{Metrics and units definition}
Energy consumption depends jointly on power draw and execution duration and in addition, online LLM services typically have certain Service Level Agreements (SLAs) they need to satisfy to guarantee user experience. Consequently, we characterize the energy consumption and performance of LLM services with three relevant metrics: 
\begin{enumerate}
    \item \emph{Mean power draw, $\bar{P}$}, (in watts): defined as the average GPU power draw sustained during inference. Throughout this paper, $\bar{P}$ refers to mean GPU power draw only. We focus on the power draw of GPUs only as prior work has identified GPUs as the dominant power consumers in LLM inference~\cite{argerich2024measuring,theodorou2024energy}. Cooling and other overheads are also excluded from $\bar{P}$.
    \item \emph{Inter-Token Latency} (ITL) (in seconds): the average time between the generation of consecutive tokens during the decode phase that the user experiences. It excludes the prefill phase and hence the Time-to-First-Token (TTFT), and is computed per request and averaged over completed requests. TTFT is the latency from request arrival to the first output token. ITL characterizes the user experience metric in LLM services because it is the longest time spent for the generation of a complete response.
    \item \emph{Serving capacity} $\lambda_{max}$ (in requests per second): the highest request rate an LLM-GPU can sustain while still serving requests as fast as they arrive. Beyond it, the queue of waiting requests grows without bound, and the service needs more GPUs.
\end{enumerate}

Typically, metrics per token are preferred over totals because they are independent of prompt and response length, enabling the comparison of the performance of LLM-GPU pairs for heterogeneous workloads. However, energy per token has limited applicability in online LLM services as $\bar{P}$ averages over idle and busy intervals and ITL characterizes per-user and per-token latency only during active generation. Therefore, we frame the optimization of online LLM services as a multi-objective problem where $\bar{P}$ characterizes energy consumption over time and ITL characterizes user experience.

\subsection{Energy and Emissions}
\label{subsec:energy-metrics}
Divide a period of operation into intervals of length $\Delta$ (e.g., one minute) in which the request rate is approximately constant, $\lambda_t$ in interval $t$. The GPU energy of a service over the period is
\begin{equation}
E=\sum_{t} E_t,\qquad E_t=k_t\,\bar P(\lambda_t/k_t)\,\Delta,\qquad k_t=\max\left(1,\lceil \lambda_t/\lambda_{max}\rceil\right),
\label{eq:energy}
\end{equation}
where $k_t$ GPUs share the load when one GPU cannot keep up with it. 

We estimate the corresponding operational emissions following a commonly used formula~\cite{rince2025ecologits}:
\begin{equation}
C=\mathrm{PUE}\sum_t I_t\,E_t,
\label{eq:emissions}
\end{equation}
with $I_t$ the carbon intensity of the electricity in interval $t$ (gCO$_2$e/kWh) and the power usage effectiveness (PUE) of the data center to account the energy used for cooling and power distribution. 
Per-request and per-token metrics can also be estimated by dividing by the number of requests or output tokens served. Unlike a per-token estimate fitted at high load as several other works~\cite{tschand2025mlperf, rince2025ecologits, mlenergy-neuripsdb25}, Equation~\eqref{eq:energy} considers the time the GPU spends idle, waiting for requests, which dominates the energy of LLM services with low to medium loads. 

Our methodology for estimating energy consumption and emissions can feed assessments that follow the ITU-T L.1801~\cite{itu-l1801} Recommendation: $E$ is the inference electricity of the use stage, and the functional unit is serving the requests of the service, with their prompt and output tokens, over the period and within its ITL target. Table~\ref{tab:l1801} maps the paper metrics to the reporting items of the ITU-T L.1801. We assume the GPUs are exclusively dedicated to the service, so all of their idle energy is allocated to it; on shared GPUs it would be allocated by usage.

\begin{table}[ht]
\centering
\small
\caption{Compatibility between our energy and emissions estimation and the reporting items of ITU-T L.1801~\cite{itu-l1801}. WattGPU+ covers one inventory item of an assessment, so the coverage is partial.}
\label{tab:l1801}
\begin{tabular}{p{0.12\linewidth}p{0.33\linewidth}p{0.47\linewidth}}
\toprule
Clause & Item & In this paper \\
\midrule
8.1.1 & Inference belongs to the use stage & $E$ is the GPU electricity of inference in the use stage (Eq.~\eqref{eq:energy}) \\
8.1.2.2 & Functional unit: function, quantity, duration, quality & Serving the requests of the service, with their prompt and output tokens, over the period and within its ITL target \\
8.1.2.3 & System boundaries & GPUs in the use stage, with facility overhead through the PUE. CPU, memory, networking, storage, training and embodied impacts are outside the boundary \\
8.1.3.2 & Energy data; measured data is preferred when available & Modeled, for when measured data is not available; evaluated against measurements (Section~\ref{sec:evaluation}) \\
8.1.3.2 & Data centre overhead & PUE (Eq.~\eqref{eq:emissions}) \\
8.1.3.2 & Emission factors & $I_t$: market-based when known, location-based otherwise \\
8.1.3.3 & Documented calculations and assumptions & Sections~\ref{sec:background} and~\ref{sec:method} \\
8.1.3.4 & Allocation of shared infrastructure & GPUs dedicated to the service, so all idle energy is allocated to it \\
8.1.5 & Uncertainty and sensitivity analysis & Prediction errors are reported (Section~\ref{sec:evaluation}); sensitivity to the PUE and $I_t$ is not analyzed \\
8.1.6 & Training and inference reported separately & Only inference is estimated \\
8.2.2--8.2.3 & Comparison of two AI systems with the same functional unit and method & GPU selection compares GPUs for the same service with the same method (Section~\ref{subsec:azure}) \\
\bottomrule
\end{tabular}
\end{table}
\section{Method}
\label{sec:method}
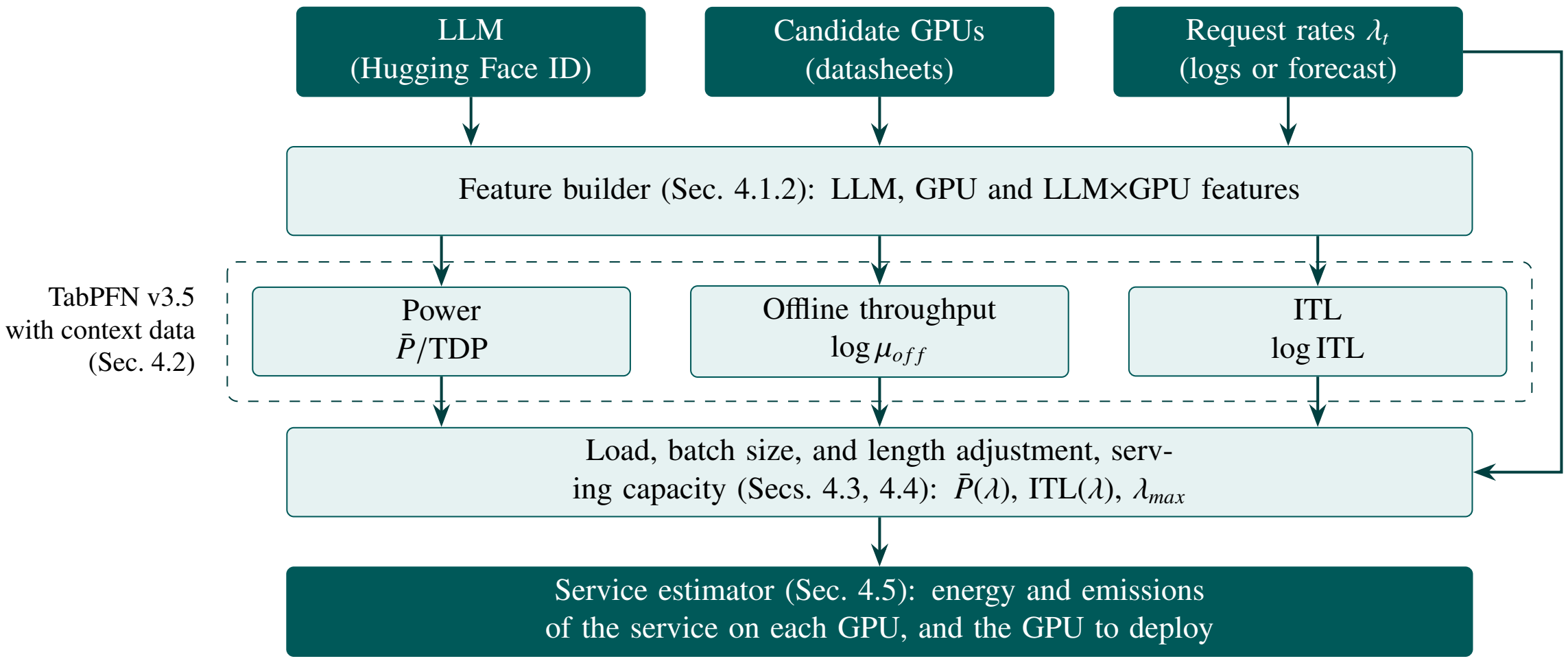
\begin{figure}[t]
\centering
\resizebox{0.92\linewidth}{!}{%
\begin{tikzpicture}[
  font=\small, >=Stealth, node distance=3mm and 6mm,
  inp/.style={draw=teal!70!black, fill=teal!70!black, text=white, rounded corners=2pt, align=center, minimum height=9mm, text width=33mm},
  box/.style={draw=teal!70!black, fill=teal!10, rounded corners=2pt, align=center, minimum height=9mm},
  arr/.style={->, thick, teal!50!black}]
\node[inp] (llm) {LLM\\(Hugging Face ID)};
\node[inp, right=of llm] (gpu) {Candidate GPUs\\(datasheets)};
\node[inp, right=of gpu] (scen) {Request rates $\lambda_t$\\(logs or forecast)};
\node[box, below=5mm of gpu, text width=118mm] (feat) {Feature builder (Sec.~\ref{subsec:features}): LLM, GPU and LLM$\times$GPU features};
\node[box, below=5mm of feat, text width=36mm] (pt) {Offline throughput\\$\log \mu_{off}$};
\node[box, left=of pt, text width=36mm] (pp) {Power\\$\bar P / \mathrm{TDP}$};
\node[box, right=of pt, text width=36mm] (pi) {ITL\\$\log \mathrm{ITL}$};
\draw[dashed, teal!50!black, rounded corners=3pt]
  ([shift={(-2.5mm,2.5mm)}]pp.north west) rectangle ([shift={(2.5mm,-2.5mm)}]pi.south east);
\node[box, below=5mm of pt, text width=118mm] (adj) {Load, batch size, and length adjustment, serving capacity (Secs.~\ref{subsec:load-adjustment}, \ref{subsec:workload}): $\bar P(\lambda)$, ITL$(\lambda)$, $\lambda_{max}$};
\node[inp, below=5mm of adj, text width=118mm] (fw) {Service estimator (Sec.~\ref{subsec:framework}): energy and emissions of the service on each GPU, and the GPU to deploy};
\draw[arr] (llm) -- (llm |- feat.north);
\draw[arr] (gpu) -- (feat);
\draw[arr] (scen) -- (scen |- feat.north);
\coordinate (rail) at ([xshift=5.5mm]pi.east);
\draw[arr] (scen.east) -| (rail |- adj.east) -- (adj.east);
\foreach \m in {pp, pt, pi} { \draw[arr] (feat.south -| \m) -- (\m); \draw[arr] (\m) -- (adj.north -| \m); }
\draw[arr] (adj) -- (fw);
\node[font=\footnotesize, align=right, anchor=east] at ([xshift=-4.5mm]pp.west) {TabPFN v3.5\\with context data\\(Sec.~\ref{subsec:learners})};
\end{tikzpicture}}
\caption{Overview of our method: the WattGPU+ pipeline. All inputs are public or already logged by the operator; no component runs the LLM on the candidate GPUs.}
\label{fig:pipeline}
\end{figure}

WattGPU+ estimates the energy of a service on a GPU that has never been measured in three steps (Figure~\ref{fig:pipeline}). First, three learned models predict the mean power draw, the ITL, and the offline throughput of an LLM on a GPU from the GPU datasheet and the Hugging Face configuration of the LLM (Sections~\ref{subsec:features} and~\ref{subsec:learners}). Because the training data contain only two request rates, analytical adjustments then carry these predictions to any request rate, batch size, and prompt and output length (Sections~\ref{subsec:load-adjustment} and~\ref{subsec:workload}). Finally, a service estimator turns the adjusted predictions into the energy and emissions of a service, and into a choice of GPU (Section~\ref{subsec:framework}). No step runs the LLM on the candidate GPUs.

\subsection{Models targets and features}
\subsubsection{Targets} 
We train three models on dataset generated with the benchmark Watt Counts (Section~\ref{sec:datasets}).
The power model predicts $\bar P/\mathrm{TDP}$ that is the fraction of rated power the GPU draws, so 
the power can be compared for GPUs with significantly different TDPs (predictions are multiplied by the TDP at 
the end). The model is trained on online and offline/batch runs, where all requests are submitted at once and the GPU is saturated -- in this way, the model can also predict the power of a saturated GPU. For saturated GPUs, we use 95th percentile of the power traces as the target because offline runs in Watt Counts are short for large GPUs (5-13s) and their mean overrepresents the ramp-up and ramp-down, over which the last requests drain.

The ITL model predicts $\log\mathrm{ITL}$ for server runs.
The throughput model predicts $\log\mu_{off}$ (offline throughput in output tokens per second), and from 
this we calculate the serving capacity $\lambda_{max}$. Latency and throughput span more than two orders of magnitude, so we use a logarithmic scale to model them.

\subsubsection{Features}
\label{subsec:features}
GPU features are extracted from the specifications of manufacturers, which are collected from the TechPowerUp GPU database. LLM features are extracted from the model config on Hugging Face. For MoE models, we separate the total number of parameters $P_{tot}$ that determines the memory footprint, and the number of active parameters $P_{act}$ per token that determines the weights to read and compute in each decode step. Weight precision is $b$ 16 bits or 4 bits for INT4 (AWQ, GPTQ) or MXFP4. Request rate is $\log(1+\lambda)$. From these inputs we calculate:

\begin{itemize}
\item \emph{Bandwidth latency} $B_{\mathrm{lat}}=P_{act}\,b/8\,/\,BW_{GPU}$. This is the time to read active weights once at the GPU memory bandwidth. This is a lower bound on a memory bound decode step. We use $P_{act}$ at its precision, so it can be used for MoE and quantized models.
\item \emph{Compute latency} $C_{\mathrm{lat}}=2P_{act}\cdot10^{9}/FLOPS_{GPU}$.
Time to compute one token at the GPU peak FP16 tensor throughput without sparsity.
\item \emph{KV-cache size per token} $m_{kv}=2\cdot L\cdot d_{kv}\cdot2$. $L$ layers.
Key-value width $d_{kv}=h_{kv}\cdot d/h$ (d is hidden size, h is attention heads and $h_{kv}$ is
key-value heads).
\item \emph{KV-cache capacity} $N_{kv}=(u\,M_{GPU}-P_{tot}\,b/8)/(m_{kv}\,T_{req})$.
How many requests can fit into the GPU memory ($M_{GPU}$) after loading weights and considering the memory usage share $u$ of vLLM. Requests are at most $T_{req}$ tokens. This gives an upper bound to the batch that the engine can run.
\item \emph{Boost ratio}. Boost clock / base clock. This reflects the movement of GPU clock (and power) between idle and busy.
\end{itemize}

Each model has a fixed feature set as shown in Table~\ref{tab:features}. The power model has a total of 13 features for GPU, LLM, and scenario. The ITL and throughput models have 14 GPU features in total, plus a load-related feature ($\log(1+\lambda)$) for ITL.

\subsection{Learners}
\label{subsec:learners}

\begin{table}[t]
\centering
\caption{Features of the power ($\bar{P}$), offline-throughput ($\mu_{off}$, used for the serving capacity) and ITL models. All features are derived or directly taken from public specifications without any runtime profiling.}
\label{tab:features}
\scriptsize
\begin{tabular}{llcccc}
\toprule
\emph{Category} & \emph{Feature} & \emph{Data Source} & \emph{$\bar{P}$} & \emph{$\mu$} & \emph{ITL} \\
\midrule
\emph{GPU} & Base Clock Frequency & GPU Specs & \checkmark & & \\
 & Boosting Ratio & Derived & \checkmark & & \\
 & Transistor Count & GPU Specs & \checkmark & & \\
 & Memory Bandwidth & GPU Specs & \checkmark & \checkmark & \checkmark \\
 & Release Year & GPU Specs & \checkmark & \checkmark & \checkmark \\
 & Memory Size & GPU Specs & & \checkmark & \checkmark \\
 & FP16 Tensor TFLOPS & GPU Specs & & \checkmark & \checkmark \\
\midrule
\emph{LLM} & Model Type & HF Metadata & \checkmark & & \\
 & Total Parameters (log) & Derived & \checkmark & & \\
 & Active Parameters (log) & Derived & \checkmark & \checkmark & \checkmark \\
 & Weight Precision $b$ & HF Metadata & \checkmark & \checkmark & \checkmark \\
 & Number of Layers & HF Metadata & \checkmark & \checkmark & \checkmark \\
 & KV Heads & HF Metadata & \checkmark & & \\
 & Attention Heads & HF Metadata & & \checkmark & \checkmark \\
 & Hidden Size & HF Metadata & & \checkmark & \checkmark \\
 & KV Width $d_{kv}$ & Derived & & \checkmark & \checkmark \\
 & KV-Cache Size per Token $m_{kv}$ & Derived & & \checkmark & \checkmark \\
\midrule
\emph{LLM$\times$GPU} & Bandwidth Latency $B_{\mathrm{lat}}$ & Derived & \checkmark & \checkmark & \checkmark \\
 & Compute Latency $C_{\mathrm{lat}}$ & Derived & & \checkmark & \checkmark \\
 & KV-Cache Capacity $N_{kv}$ & Derived & & \checkmark & \checkmark \\
\midrule
\emph{Context} & Operational Scenario & Setup & \checkmark & & \\
 & Request Rate $\log(1+\lambda)$ & Setup & & & \checkmark \\
\midrule
 & \multicolumn{2}{l}{\textit{Number of features}} & 13 & 14 & 15 \\
\bottomrule
\end{tabular}%
\end{table}

Gradient-boosted trees, used in WattGPU, have two limitations in our setting: with only 8 GPUs, they are hard to tune without overfitting, and they cannot extrapolate beyond the targets seen in training, as needed for GPUs larger or newer than the training ones. To address them, WattGPU+ uses TabPFN v3.5~\cite{grinsztajn2026tabpfn}, a transformer pre-trained on millions of synthetic tabular regression and classification tasks, designed for small datasets and used without tuning. It also takes the training data as context at prediction time, so new measurements, such as those of the target GPU, are used without retraining.

TabPFN is not trained or fine-tuned on our data: it receives the training set as context and predicts new rows in one forward pass, using in-context learning. We use its default settings except for setting the number of preprocessed views of the data to 4 instead of 8, which halved the runtime without sacrificing accuracy in our experiments. In addition, we tested the accuracy of XGBoost with hyperparameters chosen once by cross-validation on unseen LLM-GPU pairs using grid search (tree depth in $\{3,4,6,8\}$, L2 regularization in $\{1,10,100\}$, 300 trees) and then frozen; the evaluations on unseen GPUs and LLMs are never used for hyperparameter tuning. Finally, we also evaluated our approach against the original WattGPU~\cite{argerich2026wattgpu}: an XGBoost model trained on its original feature set, which describes every LLM by its total parameters at 16 bits, tuned with the same protocol -- which cannot learn the differences caused by quantization and MoE models that WattGPU+ addresses.

\subsection{Load Adjustment and Serving Capacity}
\label{subsec:load-adjustment}
The learned models predict power and ITL only at the two request rates of the training data ($\lambda \in \{0.017, 0.33\}$, i.e., 1 and 20 requests per minute). We carry the predictions to other rates with two simple analytical curves, one for power and one for ITL. Both curves end at the serving capacity of the GPU, so we first explain how we estimate it.

\subsubsection{Serving Capacity}
The serving capacity $\lambda_{max}$ of a given GPU for a given LLM is defined by the GPU throughput: if more requests arrive per second than the number of tokens per second the GPU can generate, then the GPU cannot keep up with the current request rate and requests will start queuing indefinitely. Similar to mean power draw and ITL models, we train a model to predict throughput for a given LLM-GPU pair on the data in Watt Counts plus the new data generated in this work for quantized and MoE LLMs as described in Section~\ref{sec:datasets}. Based on the serving capacity definition, we then estimate serving capacity (in requests per second) for a given GPU and LLM using its offline throughput prediction $\hat\mu_{off}$, by calculating $\hat\lambda_{max}=\hat\mu_{off}/n_{out}$, where $n_{out}$ is the output tokens per request. 

\subsubsection{Power Load Adjustment} 
The power load adjustment carries the predictions of WattGPU+ at the two fixed rates to any other rate. A GPU that serves requests alternates between two states: idle, waiting for requests, and busy, generating tokens. Its mean power is therefore a mix of its idle and busy power, weighted by the share of time it is busy, which grows with the request rate. With Poisson arrivals of rate $\lambda$ and requests that keep the GPU busy for $T$ seconds each, the probability that at least one request is in flight is $u(\lambda)=1-e^{-\lambda T}$. At high load, batches also grow and the power approaches that of a saturated GPU. The following equation captures both effects:
\begin{equation}
    \bar P(\lambda)=P_{idle}+(P_{busy}-P_{idle})\,u(\lambda)+(\hat P_{off}-P_{busy})\,\frac{\lambda}{\lambda_{max}},
    \label{eq:load-adjustment}
\end{equation}
where the last term accounts for the larger batches at high load that pull the power towards the offline power ($\hat P_{off}$ of the GPU that is saturated) as $\lambda$ approaches the full capacity $\lambda_{max}$.
All terms are known from predictions of WattGPU+: $T$ is the output tokens per request of the workload multiplied by the predicted ITL, $\hat P_{off}$ is the predicted offline power at full
load, $P_{idle}$ and $P_{busy}$ are solved from the predicted power at the two request rates in the training data, and $\lambda_{max}$ is the predicted serving capacity.

\subsubsection{ITL Load Adjustment}
In most cases in the training data, only one request is in flight because the two request rates (1 and 20 requests every 60s) cause requests to generally arrive after the first request has already been processed, therefore keeping an average batch size of about 1 for requests. In practice, measured ITL grows as the GPU approaches its full capacity, as concurrent requests are processed in batch sizes greater than one. Note that a larger batch size increases throughput and ITL: each decode step produces one token for every request in the batch, so each user waits longer for their next token.

We describe the ITL growth with an exponential curve in the utilization, estimated from the load, starting from the ITL that WattGPU+ predicts at the training rate of $\lambda=0.33$:
\begin{equation}
    \mathrm{ITL}(\lambda)=\widehat{\mathrm{ITL}}(0.33)\left[1+b\left(e^{k\min(u,1)}-e^{k u_0}\right)\right],
    \label{eq:itl-adjustment}
\end{equation}
with $u=\lambda/\hat\lambda_{max}$ the rate over the predicted capacity and $u_0=0.33/\hat\lambda_{max}$. The growth of the curve stops at the capacity of the GPU as the batch size and the parallelization of operations cannot increase further. 

The curve has two parameters: $k$, which controls the steepness of ITL near full capacity and $b$, which controls how high it rises. As both cannot be fit together, we fix $k=2$ and fit $b$. The value for $k$ was chosen as values between 1.5 and 3 with $b$ refitted obtain nearly the same error in our experiments. The value of $b$ is found on a grid from 0.02 to 0.5 that minimizes the median ITL error of load tests of other GPUs, leaving out the target GPU.

The adjustment is a simple parametric curve on top of the learned predictions and does not require any data from the target deployment: the starting ITL and the capacity both come from the learned models, the curve parameters fit the training data and the batch size is not needed, only the request load rate for which ITL will be predicted, unlike other methods~\cite{bambhaniya2024genz, rince2025ecologits} that depend on it. This is an advantage of our method as vLLM and other modern LLM inference engines have continuous batching, so the batch size is defined dynamically depending on the sporadic arrival of requests and the time it takes to generate each complete response of multiple tokens.

\subsection{Batch Size and Length Adjustment}
\label{subsec:workload}
The training data contains traces of a chat workload with input prompts with a mean of ~15 tokens and outputs with a mean of ~186 tokens and its average request rate as described in Section~\ref{sec:datasets}. As different input and output lengths impact mean power draw and ITL, partly because of the power and latency needed to compute, write, and read the KV cache at every decode step, we devise another adjustment method to use WattGPU+ predictions for workloads with arbitrary input and output lengths. In addition, benchmarks like ML.ENERGY~\cite{mlenergy-neuripsdb25} utilize fixed batch size rather than continuous batching, so the adjustment also enables the use of a fixed batch size $B$ for these configurations.

\subsubsection{ITL at fixed, arbitrary batch sizes}
Decode steps lengthen as the batch grows, so we describe this growth between two points that WattGPU+ already predicts: the ITL at $\widehat{\mathrm{ITL}}(0.33)$, at its batch size $B_0$, and the ITL of a saturated GPU, $B_{off}/\hat\mu_{off}$, from the predicted offline throughput $\hat\mu_{off}$ and the mean batch $B_{off}$ of an offline run.\footnote{In Watt Counts, offline runs submit $N=1000$ requests at once. If the scheduler admits them all, the batch drains as requests finish, with a time average of $N\bar n_{out}/n_{max}$ for $\bar n_{out}$ output tokens per request on average and at most $n_{max}$, configured to $256$; otherwise the scheduler limit $B_{max}$ is kept full until the last $B_{max}$ requests drain, which gives $B_{max}(1-B_{max}/2N)$.} Between these two points, the decode step grows linearly with the batch, as for a memory-bound step that reads the weights once and the KV cache of every request:
\begin{equation}
    \begin{gathered}
    \mathrm{ITL}(B)=\widehat{\mathrm{ITL}}(0.33)+f\,s\,(B-B_0),\\
    s=\frac{B_{off}/\hat\mu_{off}-\widehat{\mathrm{ITL}}(0.33)}{B_{off}-B_0}.
    \end{gathered}
    \label{eq:decode-step}
\end{equation}

The line that connects ITL(0.33) and the offline point rises faster than the ITL measured in our load tests, so a factor $f$ scales its slope. $f$ is fitted on our load tests data, which results to a value of $f=0.65$. Note that in this case, we use all the GPUs in our tests data because we will apply this to two GPUs for which we do not have any data (H100 SXM5 and B200 in ML.ENERGY). Moreover, we do not use this line when the request rate is known: instead, for this cases we use Equation~\eqref{eq:itl-adjustment}.

\subsubsection{Arbitrary lengths for prompts and outputs}
Wilkins et al.~\cite{wilkins2024offline} model the runtime and energy of LLM inference as a regression using the input and output tokens and their product, capturing the attention mechanism behavior in which each output token attends to all previous ones. The regression coefficients for each of the terms are fitted for each GPU. Based on their approach, we keep the product term but calculate its coefficient from the GPU specs, reducing the need for profiling: every decode step reads the KV cache of the $B$ requests in flight, so a longer mean context adds
\begin{equation}
    \mathrm{ITL}(B,\ell)=\mathrm{ITL}(B)+B\,(\ell-\ell_{WC})\,\frac{m_{kv}}{BW_{GPU}},
    \label{eq:workload-adjustment}
\end{equation}
where $\ell=n_{in}+n_{out}/2$ is the mean context of a decode step for $n_{in}$ prompt and $n_{out}$ output tokens, $\ell_{WC}=15.3+185.9/2$ measured data of Watt Counts, and $m_{kv}$ the KV-cache size per token (Section~\ref{subsec:features}). Longer contexts also leave room in memory for fewer requests, so the serving capacity is rescaled by the throughput of a full batch, $B/\mathrm{ITL}(B,\ell)$, at the number of requests whose KV cache fits at context $\ell$, relative to that at the context of Watt Counts.

\subsubsection{Power and energy} 
At a fixed batch, the request rate can be estimated using Little's law, $\lambda=B/(n_{out}\,\mathrm{ITL}(B,\ell))$, and power from Equation~\eqref{eq:load-adjustment} with the workload output length and the rescaled capacity. The energy per output token is $\bar P\cdot\mathrm{ITL}(B,\ell)/B$.

\subsection{Service Estimator}
\label{subsec:framework}
The estimator computes the energy and emissions of a service with Equations~\eqref{eq:energy} and~\eqref{eq:emissions}, using inputs that operators generally have without dedicated metering: the LLM, the GPU type, the request rates of the service over time (from its request logs or a forecast), the workload output tokens per request, and, for emissions, the PUE and the carbon intensity of the electricity mix. In addition, it predicts the number of GPUs needed from the serving capacity, $\hat k_t=\max(1,\lceil\lambda_t/\hat\lambda_{max}\rceil)$, and the power of each GPU at its share of the load, $\bar P(\lambda_t/\hat k_t)$ using the load adjustment.

\subsubsection{GPU selection} 
Given a number of candidate GPUs, the estimator predicts the power that the service consumes for each GPU and recommends the one with the lowest predicted energy. Because the estimate includes the number of GPUs, a small GPU that needs several instances at higher loads competes fairly with a large one.

\subsection{Using data from target deployments}
While WattGPU+ can generalize to unseen GPUs and LLMs, if data from the target GPU and/or LLM is available, it can be fed to WattGPU+ for improving its predictions further. The same is true for the load, batch size, and length adjustments, which can be applied with or without data from the target GPU. This is an advantage of our method against purely analytical methods, that cannot leverage or only leverage partially existing data. 
\section{Evaluation}
\label{sec:evaluation}
We evaluate WattGPU+ answering the following four questions:
\begin{enumerate}
    \item How accurately does it predict power and ITL on unseen GPUs and LLMs (Section~\ref{subsec:accuracy})?
    \item How accurately do the adjustments carry these predictions to other request rates (Section~\ref{subsec:load})?
    \item How accurately do the adjustments carry these predictions to other prompt and output lengths (Section~\ref{subsec:transfer})?
    \item How accurately does it estimate the energy of a service, and how well does it choose its GPU (Section~\ref{subsec:azure})?
\end{enumerate}
We first describe the datasets, the strategies, and the baselines used in the evaluation.

\subsection{Datasets}
\label{sec:datasets}
The Watt Counts benchmark~\cite{argerich2026watt} defines offline and online scenarios for a chat workload using questions from the dataset SQuAD 2.0~\cite{rajpurkar2016squad}. The input prompts have a mean of 15.3 tokens, and the responses have a mean of about 185.9 output tokens, with a configured maximum of 256 tokens. The Watt Counts dataset~\cite{argerich2026watt} contains traces of LLM inference power and latency measurements obtained by running the benchmark with 50 LLMs across 10 NVIDIA GPUs. Watt Counts records $\bar{P}$ under both offline and server scenarios; in the server scenarios, requests follow a Poisson distribution at two different request rates ($\lambda \in \{0.017, 0.33\}$), equivalent to 1 and 20 requests every 60 seconds, for low-load and high-load servers respectively. As the original Watt Counts dataset only contains data of 16-bit LLMs, we generate new data for 10 quantized models on 8 server-grade GPUs used also in the original dataset. The resulting dataset covers 8 different server-grade GPUs shown in Table~\ref{tab:gpus} and 60 dense and MoE LLMs from 125M to 117B parameters listed in Table~\ref{tab:llms}. We use this dataset to train and evaluate WattGPU+ predictions for mean power draw, ITL, and throughput. 

To evaluate the request load adjustment method, we additionally generate new data for two LLMs with different sizes (Llama-3.2-3B and Llama-3.1-8B) on seven of the GPUs used in the original dataset at several rates ($\lambda \in [0.1-240]$), going from very low load rates up to request rates that saturate the GPU under evaluation.

We evaluate the workload adjustment method on the ML.ENERGY dataset v3~\cite{mlenergy-neuripsdb25}, which contains data for two GPUs not present in our training data (NVIDIA H100 SXM5 80 GB and NVIDIA B200 180GB) and two different workloads: LM Arena chat (with ~670 input tokens and 644 output tokens) and GPQA (281 input tokens and 2261 output tokens).

Finally, for the services, we use one week (12--18 May 2024) of the conversation trace of Azure LLM inference services~\cite{stojkovic2025dynamollm}, aggregated per minute: 45 requests per second on average, between 17 and 85, with a daily cycle and a peak-to-mean ratio of 1.9.

\begin{table}[ht]
\centering
\caption{LLMs in the dataset: total and active parameters (billions; active only for MoE models), weight precision, and number of GPUs measured. The number of GPUs varies with whether the GPU memory fits the LLM weights.}
\label{tab:llms}
\small
\resizebox{\linewidth}{!}{%
\begin{tabular}{lrrlr@{\hspace{6mm}}lrrlr}
\toprule
LLM & Total & Active & Prec. & GPUs & LLM & Total & Active & Prec. & GPUs \\
\midrule
gpt2 & 0.12 & -- & FP16 & 8 & Llama-3.1-8B-Instruct & 8.03 & -- & BF16 & 7 \\
Qwen2.5-0.5B-Instruct & 0.49 & -- & BF16 & 8 & Meta-Llama-3.1-8B-Instruct-AWQ-INT4 & 8.03 & -- & INT4 & 6 \\
AceMath-1.5B-Instruct & 1.50 & -- & BF16 & 8 & Qwen3-8B-AWQ & 8.20 & -- & INT4 & 5 \\
Qwen2.5-1.5B-Instruct & 1.54 & -- & BF16 & 8 & Yi-1.5-9B-Chat & 9.00 & -- & BF16 & 7 \\
SmolLM2-1.7B-Instruct & 1.70 & -- & BF16 & 8 & SOLAR-10.7B-Instruct-v1.0 & 10.7 & -- & FP16 & 6 \\
granite-3.0-2b-instruct & 2.00 & -- & BF16 & 8 & gemma-3-12b-it & 12.0 & -- & BF16 & 4 \\
gemma-2-2b-it & 2.61 & -- & BF16 & 6 & Llama-2-13b-chat-hf & 13.0 & -- & FP16 & 5 \\
phi-2 & 2.70 & -- & FP16 & 8 & OLMo-2-1124-13B-Instruct & 14.0 & -- & BF16 & 5 \\
Falcon3-3B-Instruct & 3.00 & -- & BF16 & 8 & Phi-3-medium-4k-instruct & 14.0 & -- & BF16 & 5 \\
granite-3.1-3b-a800m-instruct & 3.00 & 0.80 & BF16 & 8 & Qwen3-14B & 14.0 & -- & BF16 & 4 \\
Qwen2.5-3B-Instruct & 3.09 & -- & BF16 & 8 & Qwen3-14B-AWQ & 14.1 & -- & INT4 & 6 \\
Llama-3.2-3B-Instruct & 3.21 & -- & BF16 & 8 & Qwen1.5-MoE-A2.7B-Chat & 14.3 & 2.70 & BF16 & 4 \\
Phi-3-mini-4k-instruct & 3.80 & -- & BF16 & 8 & phi-4 & 14.7 & -- & BF16 & 4 \\
Phi-tiny-MoE-instruct & 3.80 & 1.10 & BF16 & 8 & deepseek-moe-16b-base & 16.0 & 2.80 & BF16 & 4 \\
Nemotron-Mini-4B-Instruct & 4.00 & -- & BF16 & 8 & gpt-neox-20b & 20.0 & -- & FP16 & 2 \\
Llama-3.1-Minitron-4B-Width-Base & 5.00 & -- & BF16 & 8 & internlm2\_5-20b-chat & 20.0 & -- & BF16 & 3 \\
Yi-1.5-6B-Chat & 6.00 & -- & BF16 & 7 & gpt-oss-20b-BF16 & 21.0 & 3.60 & BF16 & 2 \\
gpt-j-6b & 6.05 & -- & FP16 & 8 & gpt-oss-20b & 22.0 & 3.60 & MXFP4 & 6 \\
AceMath-7B-Instruct & 7.00 & -- & BF16 & 7 & solar-pro-preview-instruct & 22.1 & -- & BF16 & 2 \\
AlphaMonarch-7B & 7.00 & -- & FP16 & 7 & Mistral-Small-24B-Instruct-2501 & 24.0 & -- & BF16 & 2 \\
NeuralBeagle14-7B & 7.00 & -- & FP16 & 7 & Mistral-Small-24B-Instruct-2501-AWQ & 24.0 & -- & INT4 & 6 \\
OLMo-2-1124-7B-Instruct & 7.00 & -- & BF16 & 7 & Mistral-Small-Instruct-2409 & 24.0 & -- & BF16 & 2 \\
OLMoE-1B-7B-0924 & 7.00 & 1.30 & BF16 & 7 & gemma-3-27b-it & 27.0 & -- & BF16 & 2 \\
Starling-LM-7B-alpha & 7.00 & -- & BF16 & 7 & gemma-3-27b-it-quantized.w4a16 & 27.0 & -- & INT4 & 5 \\
deepseek-llm-7b-chat & 7.00 & -- & BF16 & 7 & NVIDIA-Nemotron-3-Nano-30B-A3B-BF16 & 30.0 & 3.50 & BF16 & 2 \\
internlm2-7b & 7.00 & -- & BF16 & 7 & Qwen3-32B & 32.8 & -- & BF16 & 2 \\
Mistral-7B-Instruct-v0.3 & 7.25 & -- & BF16 & 7 & Qwen3-32B-AWQ & 32.8 & -- & INT4 & 5 \\
Qwen2.5-7B-Instruct & 7.62 & -- & BF16 & 7 & mixtral-8x7b-v0.1-AWQ & 47.0 & 12.9 & INT4 & 4 \\
Mistral-NeMo-Minitron-8B-Instruct & 8.00 & -- & BF16 & 7 & llama-3-70b-instruct-awq & 71.0 & -- & INT4 & 3 \\
granite-3.0-8b-instruct & 8.00 & -- & BF16 & 7 & gpt-oss-120b & 117 & 5.10 & MXFP4 & 2 \\
\bottomrule
\end{tabular}%
}
\end{table}

\begin{table*}[ht]
    \centering
    \caption{NVIDIA GPUs used in the dataset and their main technical characteristics: architecture, profile (consumer or enterprise), memory, TDPs (or their configured power limits), tensor FP16 TFLOPS without sparsity, memory bandwidth, L2 cache size, TFLOPS (without sparsity) per Watt, and release year.}
    \label{tab:gpus}
    \resizebox{1\linewidth}{!}{%
    \begin{tabular}{llccccccc}
    \toprule
    GPU & Architecture & Memory (GB) & TDP (W) & TFLOPS (FP16) & Mem BW (GB/s) & L2 Cache (MB)& TFLOPS/Watt & Year \\
    \midrule
    Tesla V100 SXM2 & Volta & 32 & 300 & 125 & 898 & 6 & 0.5 & 2018 \\
    Tesla T4 & Turing &  16 & 70 & 65 & 320 & 4 & 0.93 & 2018 \\
    A100 SXM4 & Ampere &  40 & 400 & 312 & 1555 & 40 & 0.78 & 2020 \\
    A30 PCIe & Ampere &  24 & 165 & 165 & 933 & 24 & 1.00 & 2021 \\
    L40S & Ada Lovelace &  48 & 350 & 362 & 864 & 48 & 1.03 & 2022 \\
    L4 & Ada Lovelace &  24 & 72 & 121 & 300 & 48 & 1.68 & 2023 \\
    H100 NVL & Hopper &  94 & 400 & 835 & 3940 & 50 & 2.09 & 2023 \\
    H200 SXM & Hopper &  141 & 700 & 835 & 4800 & 50 & 1.19 & 2024 \\
    \bottomrule
    \end{tabular}
    }
\end{table*} 

\subsection{Evaluation Strategies}
\label{subsec:protocol}
We evaluate the predictors with three strategies of increasing difficulty:
\begin{enumerate}
    \item \emph{5-fold Cross Validation (CV)}: the data is partitioned into 5 folds and each time, 4 are used for training and the remaining one for test. Since the data includes multiple repetitions for each (GPU, LLM) combination, we use GroupKFold keyed on these columns to prevent replicate leakage between train and test folds. In this case, each GPU and each LLM has been seen individually in training but not in that specific combination. This evaluates generalization to unseen (GPU, LLM) combinations  of known GPUs and LLMs.
    \item \emph{Leave-One-GPU-Out (LOGO)}: each GPU is left out of the training set in turn and used for testing. This evaluates generalization to completely unseen GPUs.
    \item \emph{Leave-One-LLM-Out (LOLO)}: each LLM is left out of the training set in turn and used for testing. This evaluates generalization to completely unseen LLMs.
\end{enumerate}

For each strategy, we report \emph{the median absolute percentage error (MdAPE)}, robust to outliers from very small target values, to assess prediction accuracy in absolute terms; \emph{Mean Absolute Percentage Error (MAPE)}, which includes the penalization of outliers, \emph{Pearson correlation $r$}, computed between predictions and ground truth across all test points to measure linear agreement; and \emph{Kendall $\tau$} to assess GPU and LLM rankings quality. GPU $\tau$ evaluates how well the model ranks GPUs: for each (LLM, scenario) pair in the test set, we compute the rank correlation between predicted and actual values across GPUs, and report the mean across pairs. LLM $\tau$ evaluates how well the model ranks LLMs, averaging over (GPU, scenario) pairs. Both are computed identically across CV, LOGO, and LOLO; what differs is the composition of the test set in each split.
Higher $\tau$ values indicate better ranking quality regardless of absolute prediction error. As a reference for the attainable accuracy, the \emph{run-to-run floor} predicts each run by the mean of its repetitions.

For arbitrary request rates and for estimating energy consumption and emissions, as well as GPU selection for online services (Sections~\ref{subsec:load} and~\ref{subsec:azure}), we report two evaluation settings. \emph{Without target-GPU data}, where \emph{WattGPU+ LOGO} predicts each GPU with models fitted on Watt Counts without that GPU, as for a GPU that was never measured; this evaluates the ability of WattGPU+ to generalize to unseen GPUs. And \emph{with target-GPU data}, where \emph{WattGPU+ CV} uses the models of the CV folds that hold out the LLM-GPU pair, so that the target GPU is in the training data with its other LLMs, and fits its power curve on the load test of its other LLM, except on the T4, which has one; this evaluates the accuracy of WattGPU+ once data for the target GPU and LLM are available.

\subsection{Baselines}
For a like-for-like comparison, we evaluate our approach against other methods that require no profiling of the target-GPU. Where WattGPU+ uses data from the target GPU, we also calibrate the other baselines on it for a fair comparison. Table~\ref{tab:baselines} summarizes the baselines for each prediction.

\begin{table}[ht]
\centering
\caption{Baselines for each quantity we predict. Where WattGPU+ uses data from the target GPU, GenZ is also calibrated on it.}
\label{tab:baselines}
\small
\begin{tabular}{p{0.3\linewidth}p{0.62\linewidth}}
\toprule
Prediction & Baselines \\
\midrule
Mean power draw & TDP, LS-TDP, GenZ, EcoLogits (at high load) \\
\midrule
ITL & LLM-Viewer, LLM-Viewer (KV-aware), GenZ, EcoLogits \\
\midrule
Throughput and serving capacity & LLM-Viewer, LLM-Viewer (KV-aware), GenZ \\
\midrule
Energy of services & TDP, LS-TDP, GenZ, EcoLogits, LLMCarbon \\
\midrule
GPU selection for services & TDP or LS-TDP and LLMCarbon (with the capacity of the KV-aware roofline), GenZ \\
\bottomrule
\end{tabular}
\end{table}

\begin{itemize}
    \item \emph{TDP}: the manufacturer-reported thermal design power of the GPU. Used for mean power draw and the energy of services (power $\times$ hours), and, with the capacity of the KV-aware roofline, for GPU selection.

    \item \emph{Load-scaled TDP (LS-TDP)}: $\rho_\lambda\cdot\mathrm{TDP}$, with one factor per request rate, chosen on a grid of $(0.1-1.0)$ in steps of $0.1$ to minimize the error on the whole dataset (0.2 for $\lambda=0.017$, 0.5 for $\lambda=0.33$, and 1.0 for offline), which favors it as it is calibrated on the data it needs to predict. LS-TDP is used for the same predictions as TDP.

    \item \emph{LLM-Viewer}~\cite{yuan2024llm}: the roofline model~\cite{williams2009roofline} of a decode step, from the active weights, the peak memory bandwidth and the peak FLOPS. Its \emph{KV-aware} variant adds the KV-cache reads of the batch and a fixed 2\,ms per step. Used for ITL and offline throughput. In GPU selection, the KV-aware variant is also used to predict how many GPUs a service needs.

    \item \emph{GenZ}~\cite{bambhaniya2024genz}: an analytical model that predicts latency, throughput, and power at operator (e.g., matrix multiplication, attention, element-wise operations) level for a given GPU, and uses an efficiency factor profiled on the target hardware. In our evaluation, we fit one factor for ITL and one for throughput on GPUs  excluding the one predicted, the same information WattGPU+ has access to.\footnote{The factors profiled by the authors of GenZ for the V100, A100 and H100 give higher errors on these GPUs than the ones we fit (32.8\% for ITL and 55.5\% for offline throughput, against 13.7\% and 28.9\%).} GenZ estimates power by splitting the TDP into fixed shares for static power, compute, memory and network, weighted by the utilization of each operator, a proxy that its authors do not validate and whose refinement they leave to future work. It takes the batch as an input and models neither arrivals nor idle time between requests, so at a request rate we give it the batch implied by its own ITL, solved with Little's law as for WattGPU+ (Section~\ref{subsec:load-adjustment}); this batch estimate is ours, not part of GenZ. Used for every prediction: mean power draw, ITL, throughput and serving capacity, energy per token, energy of services and GPU selection.

    \item \emph{EcoLogits}~\cite{rince2025ecologits}: estimates the energy and latency per output token from the LLM parameter counts and the batch size, with regressions fitted on H100 GPUs; it has no GPU input, so its estimates are the same on every GPU. As EcoLogits requires batch size as an input, we use the best available information on batch size in each case: the configured batch for the run on ML.ENERGY, and, where requests arrive over time, the requests in flight estimated with Little's law from its own latency at high load and from WattGPU+ ITL for services. Used for ITL and energy per token, from which we derive power at high load (energy per token $\times$ tokens per second) and the energy of services (energy per token $\times$ tokens served).

    \item \emph{LLMCarbon}~\cite{faiz2024llmcarbon}: counts $2P$ FLOPs for each processed token, for $P$ active parameters, and charges them at the GPU peak FLOPS and TDP, so its energy per token, $2P\cdot\mathrm{TDP}/\mathrm{FLOPS}$, is the same at every load and batch. It does not estimate ITL nor serving capacity, so for GPU selection we take ITL and serving capacity from the KV-aware roofline and combine it with LLMCarbon predictions. Used for the energy of services (energy per token $\times$ tokens served) and GPU selection.
\end{itemize}
For GPU selection, we also report two rules of thumb: always choosing the largest GPU, and, with load tests of every candidate, the lowest-power GPU that keeps up with the peak of the service.

To compare with WattGPU+ CV, we calibrate the analytical baselines on the target GPU measurements of all other LLMs, slightly more than a CV fold sees, which gives the other analytical baselines an advantage over WattGPU+ CV. \emph{GenZ calibrated} fits its efficiency factors on these runs in the same way as the authors of GenZ do on the target hardware. GenZ has no power calibration of its own, so for \emph{GenZ calibrated, power scaled}, we also scale its power by the median ratio of measured to estimated power on these runs.

\subsection{Server Power and Latency}
\label{subsec:accuracy}

\begin{table}[ht]
\centering
\caption{Learners for server power and ITL: MdAPE and MAPE (\%), Pearson's $r$, and Kendall's $\tau$ of the ranking of GPUs and of LLMs, on unseen LLM-GPU pairs (CV), unseen GPUs (LOGO) and unseen LLMs (LOLO).}
\label{tab:learners}
\small
\resizebox{\linewidth}{!}{%
\begin{tabular}{ll*{10}{c}}
\toprule
 & & \multicolumn{5}{c}{Mean power draw} & \multicolumn{5}{c}{ITL} \\
\cmidrule(lr){3-7}\cmidrule(lr){8-12}
Strategy & Learner & MdAPE & MAPE & $r$ & $\tau_{GPU}$ & $\tau_{LLM}$ & MdAPE & MAPE & $r$ & $\tau_{GPU}$ & $\tau_{LLM}$ \\
\midrule
\multirow{2}{*}{CV} & TabPFN (WattGPU+) & \textbf{4.4} & \textbf{6.1} & \textbf{0.99} & \textbf{0.92} & \textbf{0.76} & \textbf{3.0} & \textbf{6.4} & \textbf{0.80} & \textbf{0.97} & \textbf{0.89} \\
 & XGBoost & 5.3 & 8.2 & 0.97 & 0.88 & 0.66 & 4.7 & 8.8 & 0.78 & 0.94 & 0.84 \\
  & WattGPU~\cite{argerich2026wattgpu} & 6.3 & 9.4 & 0.95 & 0.86 & 0.59 & 9.0 & 22.9 & 0.64 & 0.76 & 0.68 \\
\midrule
\multirow{2}{*}{LOGO} & TabPFN (WattGPU+) & \textbf{15.4} & \textbf{18.3} & \textbf{0.94} & 0.75 & \textbf{0.73} & \textbf{7.9} & \textbf{11.9} & \textbf{0.74} & \textbf{0.92} & \textbf{0.84} \\
 & XGBoost & 21.2 & 22.6 & 0.91 & \textbf{0.77} & 0.63 & 8.5 & 15.9 & 0.68 & 0.89 & 0.79 \\
  & WattGPU~\cite{argerich2026wattgpu} & 20.7 & 22.1 & 0.93 & 0.73 & 0.65 & 15.6 & 32.1 & 0.52 & 0.69 & 0.70 \\
\midrule
\multirow{2}{*}{LOLO} & TabPFN (WattGPU+) & 6.6 & \textbf{10.0} & \textbf{0.96} & \textbf{0.92} & \textbf{0.57} & \textbf{4.5} & \textbf{11.1} & 0.79 & \textbf{0.97} & \textbf{0.84} \\
 & XGBoost & \textbf{6.0} & \textbf{10.0} & 0.95 & 0.89 & \textbf{0.57} & 6.0 & 11.7 & \textbf{0.85} & 0.96 & \textbf{0.84} \\
 & WattGPU~\cite{argerich2026wattgpu} & 7.1 & 12.1 & 0.91 & 0.86 & 0.47 & 9.8 & 25.2 & 0.72 & 0.93 & 0.66 \\
\bottomrule
\end{tabular}}
\end{table}

On unseen GPUs, WattGPU+ predicts server power with a 15.4\% MdAPE and ITL with 7.9\%, the lowest errors among all methods. We first compare the two learners, TabPFN~\cite{grinsztajn2026tabpfn} and XGBoost (Section~\ref{subsec:learners}), in Table~\ref{tab:learners}. TabPFN achieves the best results in CV and LOGO, with significant gains in accuracy for absolute values (MdAPE and MAPE) and more modest improvements in Pearson $r$, and GPU and LLMs rankings. 
XGBoost is able to tie the performance of TabPFN in the LOLO evaluation for both mean power draw and ITL. Based on these results, we choose TabPFN to be the regressor used by WattGPU+ -- all following tests will provide WattGPU+ results using TabPFN only.

Next, we evaluate WattGPU+ performance on unseen GPUs against the baselines: Table~\ref{tab:accuracy} reports the results. Our approach achieves the best results for both, mean power draw and ITL across all the reported metrics. WattGPU+ predicts server power with 15.4\% MdAPE, against the second best baseline: 23.7\% for LS-TDP, whose factors are fitted on the very runs it is evaluated on. TDP has a high MdAPE of 212.4\% because in services with low to medium load, the GPU spends a large part of its time idle, using only a fraction of its TDP. GenZ also has a high MdAPE of 56.2\% because its power model describes a GPU that is always busy. 

WattGPU~\cite{argerich2026wattgpu}, with its original features, predicts the server power of unseen GPUs with 20.7\% MdAPE and their ITL with 15.6\%, against 15.4\% and 7.9\% for WattGPU+. The two predictors improve for different reasons. For ITL, the new features halve MdAPE, where the MdAPE of WattGPU is 30.4\% (vs 11.9\% of WattGPU+), mainly because of its improved performance on MoE and quantized LLMs. For power, the most significant gain comes from using TabPFN. WattGPU predicts only at its two training request rates, so the load, service and GPU-selection evaluations below have no WattGPU counterpart.

\begin{table}[ht]
\centering
\caption{Server power and ITL of WattGPU+ (TabPFN) against the baselines: MdAPE and MAPE (\%), Pearson's $r$, and Kendall's $\tau$ of the ranking of GPUs and of LLMs. WattGPU+ is evaluated on unseen GPUs (LOGO); the baselines need no training data and are evaluated once on all runs, and LS-TDP is fitted on them to make the comparison fair. The run-to-run error floor is the error of predicting a run by the other repetitions of the same LLM, GPU and load.}
\label{tab:accuracy}
\small
\resizebox{\linewidth}{!}{%
\begin{tabular}{l*{10}{c}}
\toprule
 & \multicolumn{5}{c}{Mean power draw} & \multicolumn{5}{c}{ITL} \\
\cmidrule(lr){2-6}\cmidrule(lr){7-11}
Method & MdAPE & MAPE & $r$ & $\tau_{GPU}$ & $\tau_{LLM}$ & MdAPE & MAPE & $r$ & $\tau_{GPU}$ & $\tau_{LLM}$ \\
\midrule
WattGPU+ (TabPFN), LOGO & \textbf{15.4} & \textbf{18.3} & \textbf{0.94} & \textbf{0.75} & \textbf{0.73} & \textbf{7.9} & \textbf{11.9} & \textbf{0.74} & \textbf{0.92} & \textbf{0.84} \\
\midrule
TDP & 212.4 & 232.4 & 0.55 & 0.60 & -- & -- & -- & -- & -- & -- \\
LS-TDP & 23.7 & 34.2 & 0.76 & 0.60 & -- & -- & -- & -- & -- & -- \\
LLM-Viewer & -- & -- & -- & -- & -- & 33.3 & 38.8 & 0.71 & 0.88 & 0.78 \\
LLM-Viewer (KV-aware) & -- & -- & -- & -- & -- & 11.9 & 17.6 & 0.71 & 0.88 & 0.77 \\
GenZ & 56.2 & 79.0 & 0.56 & 0.55 & 0.61 & 19.7 & 24.3 & 0.71 & 0.88 & 0.80 \\
\midrule
Run-to-run error floor & 3.6 & 5.1 & 0.99 & 1.00 & 1.00 & 0.2 & 0.9 & 0.99 & 1.00 & 1.00 \\
\bottomrule
\end{tabular}}
\end{table}

For ITL, WattGPU+ reaches 7.9\% against 11.9\% for the KV-aware roofline, 19.7\% for GenZ and 33.3\% for LLM-Viewer. The use of the batch measured in flight for GenZ does not improve its predictions, since in low and medium request loads, prompts rarely arrive concurrently, and therefore a decode step rarely batches more than one request. While WattGPU+ still achieves better Pearson $r$ and GPU and LLM rankings, the other baselines are more competitive than for absolute values.

\subsection{Power, Capacity and Energy under Load}
\label{subsec:load}
Load tests show that the most energy-efficient GPU for an LLM changes with the request rate, and that each GPU stops being the best one when it reaches its serving capacity. This section first analyzes these tests and then evaluates how accurately WattGPU+ predicts the capacity of a GPU (14.1\% MdAPE on unseen GPUs) and its power and ITL at request rates outside the training data (7.4\% and 11.9\% MdAPE up to 240 requests per second).

\begin{figure*}[ht]
\centering
\includegraphics[width=\linewidth]{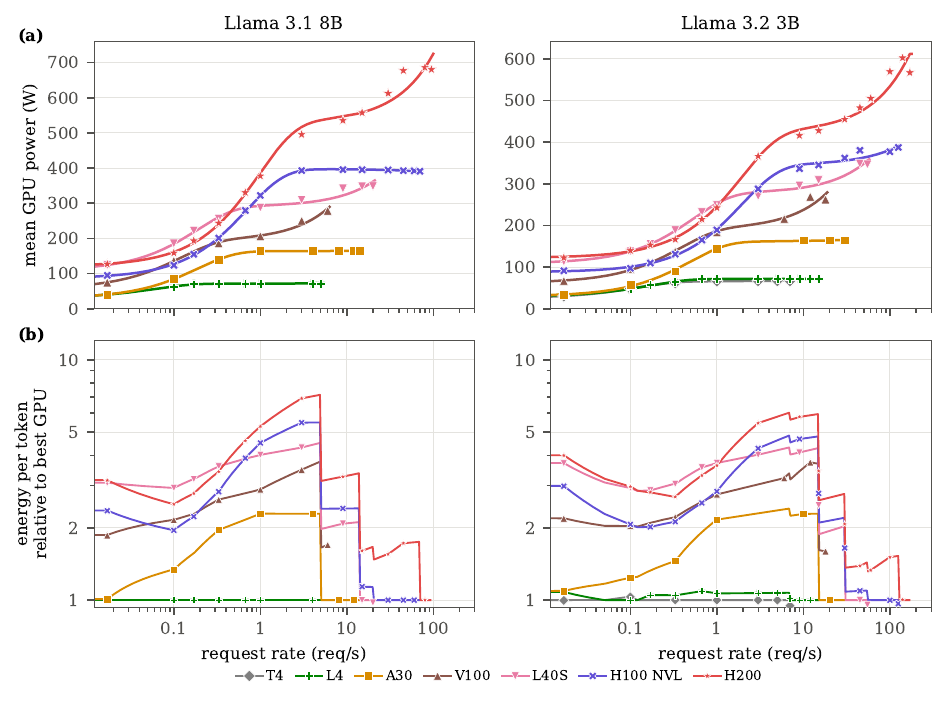}
\caption{Load tests. (a) Measured mean GPU power (markers) and Equation~\eqref{eq:load-adjustment} fitted to it (lines), on the 7 GPUs. (b) Measured GPU energy per output token of each GPU relative to the most efficient GPU that keeps up with the load (lines interpolate between the tested rates, markers): the most efficient GPU changes with the load.}
\label{fig:load}
\end{figure*}

\subsubsection{How load shapes power and energy} 
Figure~\ref{fig:load}a shows the measured power of 7 GPUs across different request rates going from 0.017 to 240. Power rises steeply at low rates, as the GPU goes from idling (waiting for requests) to being almost always busy (having at least one request in flight), and then slowly towards the GPU power limit as batches grow: an L4 serving Llama 3.1 8B, whose requests take about 16s, is busy almost all the time from 0.2 requests per second onwards, staying near its 72W limit, while an H100 NVL is busy most of the time only once it reaches ~3 requests per second. Equation~\eqref{eq:load-adjustment} describes these curves closely: fitted to each of the 13 LLM-GPU pairs in the load evaluation (7 GPUs and 2 LLMs where the T4 cannot fit one of the LLMs in memory), it has a median error of 1.1\% when all rates are fitted, and 2.3\% at rates left out of the fit, against 1.2\% and 3.3\% for a logistic curve. 

Because idle and busy power differ significantly between GPUs, the most efficient GPU for a given LLM changes depending on the load (Figure~\ref{fig:load}b). The abrupt changes in the lines show when the best GPU changes, and therefore its energy per token as related to the best GPU has a significant change. For Llama 3.1 8B, the L4 uses the least energy per token until its capacity is full (about 5 requests per second), using 4.5 times less energy than an H100 NVL at 1 request per second. From 5 requests to 14, the A30 is the most efficient, and from 14 to 20, the L40S. From about 20 requests per second, the H100 NVL is the most efficient until its full capacity (~70 requests per second) and then the H200 is the most efficient. For Llama 3.2 3B, the T4 is the most efficient up to ~7 requests per second, after that the L4 up to 15 requests per second, then the A30, and so on. 

Among the GPUs that sustain the peak of a service (Section~\ref{subsec:azure}), the worst one uses 1.3--6.6 times the energy of the best. This shows the most efficient GPU does not only depend on the LLM but also on the load of the service. Each GPU stops being the most efficient when it reaches its capacity, and the capacity also decides which GPUs can sustain the peak of a service at all, so choosing a GPU requires predicting its capacity.

\subsubsection{Serving capacity prediction} 
With the same scheduler limit configuration in both scenarios, the GPUs sustain a median of 95\% (ranging between 84--103\%) of the offline-throughput capacity under Poisson arrivals. Predicting the capacity from the predicted offline throughput by WattGPU+ obtains an MdAPE of 14.1\% on unseen GPUs, against 19.6\% for GenZ. With target-GPU data, the error is reduced to 6.2\%, against 17.0\% for GenZ calibrated. 

\begin{figure*}[ht]
\centering
\includegraphics[width=\linewidth]{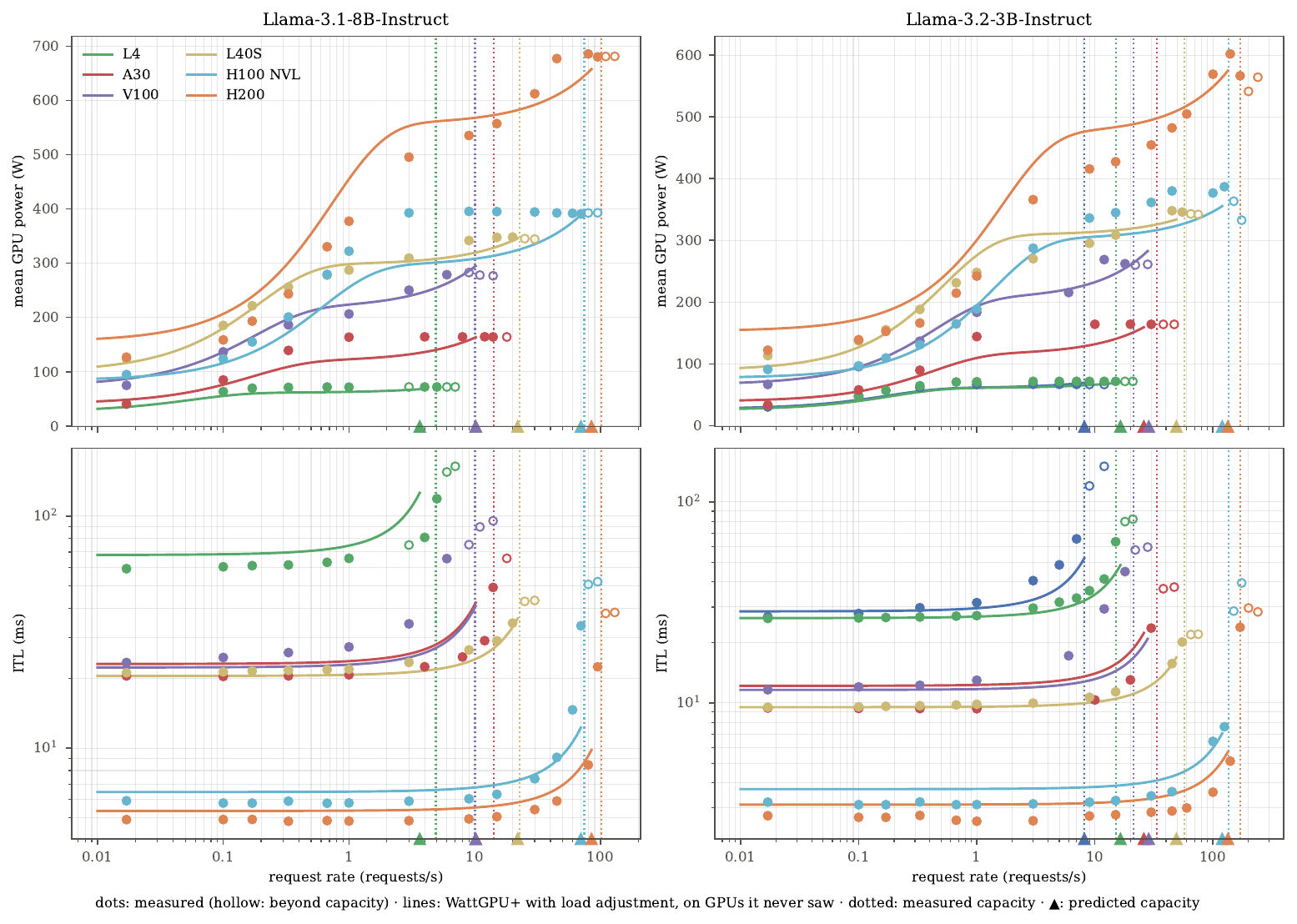}
\caption{Power (top) and ITL (bottom) under load on GPUs the model never saw: measured (filled markers at the rates the GPU keeps up with, hollow beyond its capacity) and predicted by WattGPU+ LOGO with the load adjustment (lines, up to the predicted capacity or the highest tested rate). Dotted lines mark the measured capacity and triangles the predicted one.}
\label{fig:load-curves}
\end{figure*}

\begin{table}[t]
\centering
\caption{Server power and ITL at the request rates of the load tests that are not seen during training and that the GPU keeps up with: MdAPE (\%), with MAPE in parentheses, overall and by request rate. WattGPU+ is trained with two rates: 0.017 and 0.33 requests per second. TDP and LS-TDP have no ITL of their own, and GenZ calibrated, power scaled, has the ITL of GenZ calibrated. EcoLogits and GenZ use the batch they predict with Little's law.}
\label{tab:load}
\small
\resizebox{\linewidth}{!}{%
\begin{tabular}{lccccccc}
\toprule
 & & \multicolumn{6}{c}{Request rate (requests per second)} \\
\cmidrule(lr){3-8}
Method & All & 0.1--0.5 & 0.5--2 & 2--10 & 10--40 & 40--100 & 100--240 \\
\midrule
\multicolumn{8}{l}{\textbf{Mean power draw}} \\
\multicolumn{8}{l}{\textit{Without target-GPU data}} \\
WattGPU+ LOGO without load adj. & 36.0 (36.2) & 36.5 (31.1) & 20.3 (21.0) & 30.1 (33.1) & 48.0 (44.4) & 56.1 (56.6) & 64.8 (65.0) \\
WattGPU+ LOGO (after load adj.) & \textbf{7.4} (\textbf{9.5}) & \textbf{10.3} (\textbf{11.0}) & \textbf{13.3} (\textbf{13.4}) & 7.3 (\textbf{9.4}) & 5.0 (\textbf{7.0}) & 4.7 (\textbf{5.8}) & \textbf{4.6} (\textbf{4.7}) \\
TDP & 15.2 (53.4) & 155.0 (166.9) & 41.0 (57.5) & \textbf{4.4} (16.3) & \textbf{1.4} (12.1) & \textbf{2.9} (10.3) & 16.3 (14.4) \\
LS-TDP & 47.6 (42.2) & 49.0 (46.7) & 37.9 (34.7) & 47.8 (41.9) & 49.3 (44.0) & 48.6 (44.8) & 41.9 (42.8) \\
GenZ & 36.5 (38.1) & 42.7 (53.7) & 37.3 (33.9) & 39.2 (36.6) & 34.6 (34.1) & 30.3 (31.1) & 27.9 (27.7) \\
EcoLogits & 91.9 (148.3) & 96.3 (95.3) & 84.3 (78.1) & 65.6 (77.6) & 99.0 (152.4) & 333.9 (355.6) & 765.3 (722.5) \\
\multicolumn{8}{l}{\textit{With target-GPU data}} \\
WattGPU+ CV (after load adj.) & \textbf{2.5} (\textbf{4.5}) & \textbf{2.8} (\textbf{3.9}) & \textbf{1.2} (\textbf{4.0}) & \textbf{3.5} (\textbf{5.2}) & \textbf{6.2} (\textbf{5.4}) & \textbf{2.3} (\textbf{3.4}) & \textbf{3.4} (\textbf{3.3}) \\
GenZ calibrated & 37.1 (37.9) & 42.8 (53.7) & 37.2 (34.0) & 40.3 (37.0) & 37.1 (34.5) & 26.0 (28.5) & 24.3 (24.5) \\
GenZ calibrated, power scaled & 29.5 (34.7) & 20.5 (25.8) & 27.3 (27.6) & 29.9 (35.4) & 29.4 (38.4) & 52.8 (49.3) & 52.4 (53.6) \\
\midrule
\multicolumn{8}{l}{\textbf{ITL}} \\
\multicolumn{8}{l}{\textit{Without target-GPU data}} \\
WattGPU+ LOGO without load adj. & 12.8 (20.8) & 9.8 (\textbf{9.4}) & \textbf{9.2} (\textbf{11.1}) & 16.7 (21.7) & 16.8 (27.4) & 37.5 (34.7) & 51.8 (59.4) \\
WattGPU+ LOGO (after load adj.) & \textbf{11.9} (\textbf{16.7}) & \textbf{9.2} (9.8) & 11.8 (11.8) & \textbf{16.0} (\textbf{19.2}) & \textbf{14.0} (\textbf{20.3}) & \textbf{19.1} (\textbf{22.0}) & \textbf{11.1} (\textbf{31.5}) \\
GenZ & 22.2 (23.6) & 22.2 (18.7) & 21.5 (17.3) & 18.4 (19.4) & 18.4 (24.0) & 31.9 (39.6) & 63.1 (70.1) \\
EcoLogits & 334.7 (1595) & 130.8 (233.3) & 134.5 (251.2) & 103.1 (402.8) & 680.2 (3511) & 3968 (5063) & 4382 (4088) \\
\multicolumn{8}{l}{\textit{With target-GPU data}} \\
WattGPU+ CV (after load adj.) & \textbf{4.8} (\textbf{10.4}) & \textbf{3.7} (\textbf{3.5}) & 3.7 (\textbf{3.8}) & \textbf{6.3} (\textbf{9.3}) & \textbf{10.2} (\textbf{15.7}) & \textbf{16.1} (\textbf{21.4}) & \textbf{16.3} (\textbf{32.7}) \\
GenZ calibrated & 13.8 (18.7) & 6.8 (8.8) & \textbf{3.0} (8.0) & 15.4 (17.7) & 19.1 (27.2) & 23.0 (31.5) & 58.4 (62.9) \\
\bottomrule
\end{tabular}}
\end{table}

\subsubsection{Load adjustment} 
Results for the load adjustment for WattGPU+ predictions are shown in Table~\ref{tab:load}. For mean power draw, without target-GPU data, the load adjustment reduces the MdAPE from 36.0\% to 7.4\% and keeps it at or below 13.3\% at every request rate up to 240 requests per second. Using TDP as the estimate for mean power draw achieves good MdAPE for request rates over 2 since the GPU is busy most of the time with a mean power draw close to its TDP, but it is still worse than WattGPU+ in MAPE, as large GPUs can handle the load without reaching their TDP. With target-GPU data, the MdAPE falls to 2.5\%, while calibrating GenZ on the same GPU does not improve it (37.1\%); scaling its power improves but still obtains a high MdAPE at 29.5\%. 

The ITL model, trained at two rates under 0.5, already predicts ITL with good accuracy where about one request is in flight: over all rates, its error is 12.8\% on its own. The load adjustment reduces it further to 11.9\%, and it mainly matters in high request rates: it reduces the MdAPE from 37.5\% for requests 40-100 to 19.1\%, and from 51.8\% to 11.1\%. We hypothesize this is because in these cases, the number of requests in flight increase, and therefore, the batch size used by vLLM. 

Analytical models, such as GenZ and EcoLogits, describe a busy GPU, so we also evaluate WattGPU+ with them where these baselines should be strongest: the load-test rates, grouped by the GPU utilization as a percentage of the measured capacity $\lambda_{max}$ of the GPU. Results are shown in Table~\ref{tab:highload}. Since GenZ and EcoLogits predict power and ITL for a given batch size, we evaluate them with two ways to define their batch sizes. The \emph{predicted} batch size is the one each method obtains on its own with Little's law, $B = 1 + \lambda\, n_{out}\, \mathrm{ITL}(B)$, using its own predicted ITL, capped at the maximum number of sequences of the engine and at the sequences whose KV cache fits in memory. The \emph{measured} batch size is derived from the measured request latency in our experiments as $1 + \lambda$ times the mean request latency, which requires running the service on the target GPU. WattGPU+ does not use the batch size to predict power or ITL, so its errors are the same in both cases. Near full capacity (above 75\%), the load adjustment reduces the ITL MdAPE from 51.8\% to 16.2\%, which supports our hypothesis. The advantage of using TDP is clearer here: TDP achieves the lowest MdAPE when the GPU utilization is over 50\%, even though its MAPE is still mixed. The main complexity of using TDP is to estimate how busy the GPU will be, which depends on the GPU specs, the LLM architecture, the input and output lengths, and the load; the first two are seamlessly managed by WattGPU+, making this task easier. Moreover, WattGPU+ with its load adjustment is the most accurate for mean power draw overall across all utilization rates, and for ITL at every utilization except 25--50\%, where GenZ is slightly more accurate in MdAPE but still less accurate in MAPE.

\begin{table}[t]
\centering
\caption{Power and ITL on GPUs the model never saw at the load-test rates the GPU keeps up with (not in Watt Counts), by utilization (rate over measured capacity): MdAPE (\%), with MAPE in parentheses. Each method either predicts the batch (requests in flight) from its own ITL with Little's law, or is given the batch from the load tests. WattGPU+ is WattGPU+ LOGO; its power and ITL, which includes the ITL load adjustment, do not use the batch, so only the predicted batch itself depends on Little's law. TDP predicts power only and does not use the batch.}
\label{tab:highload}
\small
\begin{tabular}{lllccccc}
\toprule
 & & & & \multicolumn{4}{c}{Utilization} \\
\cmidrule(lr){5-8}
Target & Batch & Method & All (104) & $<$25\% & 25--50\% & 50--75\% & $\geq$75\% \\
\midrule
\multirow{8}{*}{Power} & \multirow{4}{*}{Predicted} & WattGPU+ & \textbf{7.4} (\textbf{9.5}) & \textbf{12.3} (\textbf{12.1}) & 7.3 (\textbf{8.7}) & 7.2 (6.8) & 3.4 (\textbf{3.5}) \\
 & & TDP & 15.2 (53.4) & 45.0 (87.3) & \textbf{4.3} (12.6) & \textbf{3.1} (\textbf{5.6}) & \textbf{1.2} (4.0) \\
 & & GenZ & 36.5 (38.1) & 37.6 (40.5) & 39.9 (37.0) & 36.3 (36.3) & 33.4 (32.3) \\
 & & EcoLogits & 91.9 (148.3) & 87.3 (74.8) & 82.2 (106.8) & 190.8 (224.8) & 360.8 (372.9) \\
\cmidrule(lr){2-8}
 & \multirow{4}{*}{Measured} & WattGPU+ & \textbf{7.4} (\textbf{9.5}) & \textbf{12.3} (\textbf{12.1}) & 7.3 (\textbf{8.7}) & 7.2 (6.8) & 3.4 (\textbf{3.5}) \\
 & & TDP & 15.2 (53.4) & 45.0 (87.3) & \textbf{4.3} (12.6) & \textbf{3.1} (\textbf{5.6}) & \textbf{1.2} (4.0) \\
 & & GenZ & 34.2 (36.3) & 37.7 (40.5) & 39.1 (36.0) & 33.4 (30.8) & 25.6 (26.2) \\
 & & EcoLogits & 94.0 (152.1) & 87.3 (75.7) & 108.3 (118.4) & 197.7 (236.1) & 361.4 (375.5) \\
\midrule
\multirow{6}{*}{ITL} & \multirow{3}{*}{Predicted} & WattGPU+ & \textbf{11.9} (\textbf{16.7}) & \textbf{11.6} (\textbf{11.5}) & 18.8 (\textbf{17.0}) & \textbf{24.2} (\textbf{25.9}) & \textbf{16.2} (\textbf{28.1}) \\
 & & GenZ & 22.2 (23.6) & 21.9 (18.0) & \textbf{17.6} (19.6) & 32.1 (31.5) & 42.6 (40.6) \\
 & & EcoLogits & 334.7 (1595) & 340.1 (1211) & 453.7 (3368) & 224.3 (1968) & 330.9 (1211) \\
\cmidrule(lr){2-8}
 & \multirow{3}{*}{Measured} & WattGPU+ & \textbf{11.9} (\textbf{16.7}) & \textbf{11.6} (\textbf{11.5}) & 18.8 (\textbf{17.0}) & \textbf{24.2} (\textbf{25.9}) & \textbf{16.2} (28.1) \\
 & & GenZ & 22.0 (20.8) & 21.8 (17.8) & \textbf{16.3} (18.5) & 29.6 (29.0) & 31.2 (\textbf{27.9}) \\
 & & EcoLogits & 167.6 (330.3) & 248.6 (309.7) & 174.0 (339.5) & 86.6 (303.6) & 180.8 (401.8) \\
\bottomrule
\end{tabular}
\end{table}

\subsection{Arbitrary lengths for prompts and outputs}
\label{subsec:transfer}

\begin{table}[t]
\centering
\caption{LM Arena chat on ML.ENERGY, on two GPUs not in Watt Counts: MdAPE (\%), with MAPE in parentheses, of power, ITL and energy per output token at the batch size of the run. WattGPU+ is trained on all of Watt Counts and uses no measurement of these GPUs. EcoLogits does not estimate power.}
\label{tab:transfer}
\small
\begin{tabular}{llccc}
\toprule
GPU & Method & Power & ITL & Energy/token \\
\midrule
\multirow{4}{*}{\shortstack[l]{H100 SXM\\(46 runs)}} & WattGPU+, load adjustment & \textbf{8.9} (\textbf{10.4}) & 27.1 (26.1) & 35.7 (33.8) \\
 & WattGPU+, load and workload adj. & 10.2 (11.9) & \textbf{7.1} (\textbf{11.6}) & \textbf{11.9} (\textbf{14.2}) \\
 & GenZ & 28.4 (27.5) & 14.6 (19.1) & 40.4 (42.4) \\
 & EcoLogits & -- & 164.8 (178.8) & 56.1 (53.3) \\
\midrule
\multirow{4}{*}{\shortstack[l]{B200\\(62 runs)}} & WattGPU+, load adjustment & 15.8 (19.5) & 35.8 (37.2) & 46.0 (47.5) \\
 & WattGPU+, load and workload adj. & \textbf{13.9} (\textbf{18.2}) & \textbf{17.9} (\textbf{25.9}) & \textbf{31.0} (\textbf{32.0}) \\
 & GenZ & 27.8 (25.1) & 33.7 (39.3) & 55.7 (60.0) \\
 & EcoLogits & -- & 264.3 (289.4) & 52.0 (62.9) \\
\bottomrule
\end{tabular}
\end{table}

WattGPU+ was trained with traces of LLM inference with short prompts and outputs of at most 256 tokens, at low request rates. In this section, we test the ability of our approach to generalize to other workloads with arbitrary input and output lengths. For this task, we use ML.ENERGY~\cite{mlenergy-neuripsdb25}, which differs in input and output lengths, as well as in request rates to our training data: input prompts and outputs are longer, with each run holding a fixed batch of 8 to 2,048 requests, which is only achievable in high load settings. In addition, its H100 SXM (different from the H100 NVL in Watt Counts) and B200 are not in our training data, so this test evaluates generalization to unseen GPUs, unseen request rates, and unseen input and output lengths.

We predict each run from the manufacturer reported specs of the GPU and the batch size $B$ of the run as defined in the ML.ENERGY dataset: the load adjustment places the GPU at the rate $\lambda=B/(n_{out}\,\mathrm{ITL})$ at which $B$ requests are in flight, and the workload adjustment accounts for the prompt and output lengths of the run. GenZ receives the batch size and mean decode context of each run, with its efficiency factor fitted on all GPUs of our training data. In addition, we evaluate the workload adjustment defined in Section~\ref{subsec:workload}. Results are shown in Table~\ref{tab:transfer}. 

WattGPU+ is the most accurate on every quantity and GPU. It predicts power with 10.2\% on the H100 and 13.9\% on the B200, at most half of the MdAPE of GenZ (28.4\% and 27.8\%). The load adjustment alone leaves ITL underestimated (27.1\% and 35.8\%). We hypothesize this is because a chat context of about 1000 tokens makes every decode step read several times the KV cache of the requests in our training data. With the workload adjustment, ITL is predicted with 7.1\% and 17.9\% MdAPE for the H100 and B200 respectively, around half of the MdAPE of GenZ and a magnitude of order less than EcoLogits -- this last was made to predict energy per token, so its natural that its ITL MdAPE is high. For energy per token, WattGPU+ is also the best with 11.9\% and 31.0\% for each GPU, against 40.4\% and 55.7\% for GenZ, and 52.0 and 56.1\% for EcoLogits. 
The B200 is the harder GPU: newer than any GPU in the training data, with a TDP higher than all of the GPUs at 1000W and a also a higher memory bandwidth, of 7.7TB/s. As shown in the previous sections, including data from this GPU would likely reduce this error significantly. 

\subsection{LLM Services on Production Traces}
\label{subsec:azure}
This section asks whether WattGPU+ can replace load tests when estimating the energy of a service and choosing its GPU. Without any data from the target GPU, it estimates the weekly energy with an 11\% MdAPE, about three times lower than any baseline, and picks the most energy-efficient GPU in 78\% of the cases. We evaluate the service estimator on semi-synthetic data that follow the Azure LLM trace: its per-minute request rate is scaled to a peak of 0.1 to 160 requests per second, to simulate from a lightly used internal assistant to a busy production service. Each service runs Llama 3.1 8B or Llama 3.2 3B with the request sizes, for which the load data give the measured power at every rate. The measured weekly energy of a service on a GPU integrates the measured power curve minute by minute.

\begin{table}[t]
\centering
\caption{Weekly GPU energy of services that follow the Azure trace: MdAPE (\%), with MAPE in parentheses, by peak request rate and over all 91 service-GPU combinations (LLM, GPU and peak for which one GPU sustains the peak). All methods are evaluated minute by minute.}
\label{tab:azure}
\small
\resizebox{\linewidth}{!}{%
\begin{tabular}{lcccccc}
\toprule
Method & 0.1 & 1 & 10 & 40 & 80 & All (91) \\
\midrule
\multicolumn{7}{l}{\textit{Without target-GPU data}} \\
WattGPU+ LOGO & \textbf{9.9} (\textbf{11.5}) & \textbf{13.3} (\textbf{12.3}) & \textbf{10.7} (\textbf{11.8}) & \textbf{11.0} (\textbf{8.2}) & \textbf{6.9} (\textbf{8.8}) & \textbf{11.0} (\textbf{11.4}) \\
LS-TDP $\times$ hours & 45.3 (40.0) & 31.7 (33.7) & 42.1 (38.9) & 43.3 (39.6) & 46.2 (39.7) & 40.0 (36.9) \\
TDP $\times$ hours & 173 (204) & 55.0 (72.0) & 15.9 (22.3) & 13.5 (20.7) & 7.5 (20.6) & 32.5 (71.4) \\
GenZ $\times$ hours & 37.0 (62.3) & 32.4 (33.1) & 38.6 (35.4) & 39.1 (34.6) & 34.6 (32.4) & 37.0 (38.3) \\
EcoLogits (per token) & 97.9 (97.4) & 89.0 (85.2) & 40.6 (46.1) & 86.5 (85.0) & 173 (197) & 85.0 (79.7) \\
LLMCarbon (per token) & 99.9 (99.8) & 99.3 (99.0) & 96.1 (94.9) & 91.0 (91.9) & 91.2 (87.8) & 98.7 (96.8) \\
\midrule
\multicolumn{7}{l}{\textit{With target-GPU data}} \\
WattGPU+ CV & \textbf{3.3} (\textbf{4.4}) & \textbf{0.8} (\textbf{3.3}) & \textbf{7.8} (\textbf{7.3}) & \textbf{8.4} (\textbf{7.8}) & \textbf{3.9} (\textbf{7.5}) & \textbf{3.4} (\textbf{5.1}) \\
GenZ calibrated $\times$ hours & 37.0 (62.3) & 32.4 (33.2) & 39.3 (35.6) & 40.2 (33.9) & 30.7 (30.4) & 37.0 (38.2) \\
GenZ calibrated, power scaled $\times$ hours & 34.3 (42.4) & 22.6 (19.7) & 33.7 (39.6) & 55.9 (51.0) & 56.3 (57.5) & 29.6 (34.1) \\
\bottomrule
\end{tabular}}
\end{table}

\subsubsection{Energy and emissions} Table~\ref{tab:azure} reports the error of the weekly energy estimations for the service, which is the quantity operators generally report and plan for. For unseen GPUs, WattGPU+ achieves an MdAPE of 11.0\%, ~3 times lower than the other baselines without target-GPU data, and with at most an MdAPE of 13.3\% across all service sizes, from 0.1 to 160 requests per second at peak. With target-GPU data, the error falls to 3.4\%, more than 9 times lower than GenZ with the same data (37.0\%, or 29.6\% with its power scaled), and at most 9.5\% across all service sizes. 

TDP $\times$ hours is the best baseline, with a 32.5\% MdAPE: TDP is a good estimate of the power of a busy GPU, but it overestimates the energy of lightly loaded services by up to 173\%. The other baselines err in opposite directions depending on the load. EcoLogits multiplies an energy per token by the tokens served and misses idle power, so it underestimates lightly loaded services (by 89--98\%); at high load it overestimates them (by 87--173\%), because its regressions are fitted on H100 GPUs rather than the GPU in use. LLMCarbon, which derives the energy per token from the FLOPS and TDP of the GPU, underestimates every service, by 85\% at 160 requests per second and up to 100\% at 0.1. LS-TDP is off by about 40\% because the right load factor differs from GPU to GPU. GenZ, with the batch predicted from its own ITL, overestimates the smallest services and underestimates the others by up to 40\%, for an overall MdAPE of 37\%. WattGPU+ slightly underestimates the energy on unseen GPUs, and with target-GPU data its errors show no clear bias.

Based on the energy used, we calculate emissions using Equation~\eqref{eq:emissions} and the grid carbon intensities of different Google Cloud regions~\cite{google2025regioncarbon}. The weekly GPU emissions of the services on their most efficient GPU range from 0.2kg of CO$_2$e for Llama 3.2 3B, with peak 0.1 requests per second, in a region with 30g/kWh, to 66kg for Llama 3.1 8B, with a peak of 80 requests per second, at 598g/kWh, before the PUE. For a given service, the region changes the emissions by a factor of 20 and the GPU by a factor of up to 6.6.

\subsubsection{GPU selection}
We use each method to pick the GPU with the lowest estimated weekly energy that achieves a mean ITL Service Level Agreement (SLA) of 10, 20, 30, and 40ms for each service, with as many GPUs as the estimates of the method it requires (based on the estimated GPU capacity). We measure the regret of the pick, which is its extra weekly energy over the best pick, measured with the number of GPUs each type actually needs. Each method excludes the GPUs whose predicted ITL exceeds the limit in any minute of the week, with its own number of GPUs. Results are shown in Table~\ref{tab:sla}.
Three results are important: whether a method picks the GPU with the lowest measured energy, how much extra energy its pick uses when it meets the limit (regret), and how often the pick exceeds the limit. Regret is computed only over the picks that meet the limit, so it must be read with the violation columns: a method that picks GPUs that are too slow is not charged for them in energy.

Without target-GPU data, WattGPU+ and GenZ choose equally well in energy: they pick the best GPU in 78.2\% and 75.6\% of the cases, with a mean regrets of 7.3\% and 6.4\%. They differ in whether the picks respect the limit. The picks of WattGPU+ exceed it in 0.5\% of the minutes of the week and in 5.1\% of the cases, against 5.7\% and 14.1\% for GenZ, because WattGPU+ ITL predictions are more accurate under load (Section~\ref{subsec:load}). The difference is largest at the tighter limits, where the choice depends on predicting latency: at 10--20ms WattGPU+ picks the best GPU in 84\% of the cases, against 79\% for GenZ, while at 30--40ms both pick it in 73\%. The largest regret of WattGPU+ (139.7\%) comes from one costly pick, an H100~NVL for Llama~3.1~8B at 5 requests per second. The TDP-based selection has the lowest mean regret (0.6\%) only because the roofline overestimates the capacity of small GPUs: its picks exceed the limit in 26.0\% of the minutes and in 41.0\% of the cases. LLMCarbon rarely exceeds the limit (0.7\%) but picks the best GPU in only 39.7\% of cases, with a mean regret of 56.8\%, as it favors the GPU with the highest FLOPS per Watt.

With target-GPU data, WattGPU+ picks the best GPU in 85.9\% of the cases and exceeds the limit in 2.1\% of the minutes, against 80.8\% and 5.4\% for GenZ calibrated. GenZ calibrated has no regret on the picks that meet the limit, while WattGPU+ has a mean regret of 1.6\%, so calibration leaves the two close in energy and WattGPU+ ahead in meeting the limit. Its violations are spread over more cases than without target-GPU data (10.3\% against 5.1\%), since its capacity estimates become less conservative.

The two reference rules show the extreme cases of the problem. Always choosing the largest GPU almost never violates the SLA (1.3\% of the cases) but uses 98.2\% more energy on average. Choosing the smallest GPU that keeps up with the peak of the service matches WattGPU+ with target-GPU data in the share of best picks (85.9\%), with a higher mean regret (5.7\% against 1.6\%). However, this approach requires a load test of every candidate GPU with the LLM used by the service, which is the cost that WattGPU+ avoids. 

\begin{table}[tbp]
\centering
\caption{Choosing the GPU of a service with a limit on its mean ITL, pooled over limits of 10, 20, 30 and 40ms; 78 service-limit cases, as no GPU meets 10 or 20ms for one service): share of cases in which the method picks the GPU with the lowest measured energy among those that meet the limit, energy regret (\%) over the picks that meet it, share of the minutes of the week in which the pick exceeds the limit (Viol.), and share of cases in which it exceeds it at least once. The largest GPU and the smallest GPU that keeps up are reference rules.}
\label{tab:sla}
\small
\begin{tabular}{lcccccc}
\toprule
 & Best GPU & \multicolumn{3}{c}{Energy regret (\%)} & SLA Violations & Cases with \\
\cmidrule(lr){3-5}
Method & picked (\%) & Median & Mean & Max & (\%) & viol. (\%) \\
\midrule
\multicolumn{7}{l}{\textit{Without target-GPU data}} \\
WattGPU+ LOGO & \textbf{78.2} & \textbf{0.0} & 7.3 & 139.7 & \textbf{0.5} & \textbf{5.1} \\
TDP or LS-TDP, LLM-Viewer capacity & 57.7 & \textbf{0.0} & \textbf{0.6} & \textbf{29.2} & 26.0 & 41.0 \\
LLMCarbon (per token) & 39.7 & 38.0 & 56.8 & 331.8 & 0.7 & \textbf{5.1} \\
GenZ & 75.6 & \textbf{0.0} & 6.4 & 95.9 & 5.7 & 14.1 \\
\midrule
\multicolumn{7}{l}{\textit{With target-GPU data}} \\
WattGPU+ CV & \textbf{85.9} & \textbf{0.0} & 1.6 & 97.8 & \textbf{2.1} & \textbf{10.3} \\
GenZ calibrated & 80.8 & \textbf{0.0} & \textbf{0.0} & \textbf{0.0} & 5.4 & 17.9 \\
GenZ calibrated, power scaled & 79.5 & \textbf{0.0} & 1.1 & 29.9 & 5.2 & 15.4 \\
\midrule
\multicolumn{7}{l}{\textit{Reference rules}} \\
Largest GPU (H200) & 5.1 & 76.5 & 98.2 & 441.5 & 0.0 & 1.3 \\
Smallest GPU that keeps up (data-based) & 85.9 & 0.0 & 5.7 & 89.4 & 3.8 & 3.8 \\
\bottomrule
\end{tabular}
\end{table}
\section{Discussion}
\label{sec:discussion}
In LLM inference services with low and medium load, the GPU spends most of its time waiting for requests, so its idle power, not the work per request, strongly influences the overall energy consumption the service will have. Most approaches nowadays scale an energy per token fitted at high load~\cite{rince2025ecologits, aienergyscore-leaderboard, mlenergy-neuripsdb25} and miss this term; and commonly used heuristics such as TDP or TFLOPS per Watt and methods that leverage them such as LLMCarbon~\cite{faiz2024llmcarbon} assume the GPU is always busy and are therefore not indicative of the real energy consumption a service will have. For lightly loaded services, the estimates of these approaches are off by large factors, in opposite directions depending on the load (Section~\ref{subsec:azure}), affecting their ability to select the most-efficient GPU, favoring GPUs that are efficient only when saturated and ignoring how much energy each GPU spends at the typical load of the service. WattGPU+ predicts the power at the actual load of the service, which is what both its overall energy consumption and the choice of its GPU depend on.

\paragraph{Without measurements} Once a service is running, its energy can be metered with hardware power meters if it is running on-premises or, if it runs on the cloud, with software tools~\cite{argerich2024measuring, codecarbon}. WattGPU+ supports operators in decisions taken before deployment: which GPU to buy or reserve for a new service, how many, what the service will consume and emit, and whether moving it to another GPU type would save energy. These what-if questions involve GPUs the operator does not (yet) have, and the estimates replace a benchmark campaign on each of them. An advantage of our approach is that when a candidate GPU has already been measured with other LLMs, adding those runs to the training data reduces the energy error significantly (from 11.0\% to 3.4\% in our experiments) and raises the share of services that get the best GPU (from 78\% to 86\% as shown in Tables~\ref{tab:azure} and~\ref{tab:sla}). In addition, WattGPU+ is useful to estimate the emissions of services that cannot be directly measured such as those run by third-parties, or those where the environments limit the use of measurement tools.

\paragraph{Energy-aware resource management} The load analysis has direct consequences for provisioning. Below its capacity, the smallest GPU that hosts the LLM is usually the most energy-efficient as long as it achieves user experience SLAs such as ITL, and a service that outgrows it is often served more efficiently by several small GPUs than by one large GPU (Section~\ref{subsec:azure}). Since idle power dominates lightly loaded services, consolidating them on fewer GPUs or scaling the number of GPUs with the daily load, saves energy that a per-token view of efficiency does not reveal; Equation~\eqref{eq:energy} quantifies these savings for a given load curve.

\paragraph{Learned and analytical models} Analytical models, such as GenZ~\cite{bambhaniya2024genz} or LLMCarbon~\cite{faiz2024llmcarbon}, capture how latency and throughput scale with GPU bandwidth and FLOPS, but either assume ideal hardware and engine efficiency or require profiling data to estimate efficiency factors; learned models capture the efficiencies but must extrapolate to an unseen GPUs from a few others. WattGPU+ takes the structure from analytical reasoning and leverages input from learned models: the queueing model of power and the linear growth of the decode step have few parameters, all set by the learned predictions at the two ends of the load range. Thanks to this combination, WattGPU+ ITL predictions achieve robust results even at high load, where the predictions of GenZ are underestimated by up to 43\% (Table~\ref{tab:highload}). The power estimations of GenZ are off by about 35\% on busy GPUs, but similarly on every GPU, so with our batch estimate it ranks GPUs about as well as WattGPU+ without target-GPU data (Table~\ref{tab:sla}), while only the learned model estimates the energy of the service. The two also differ in what they do with data from the target GPU: WattGPU+ gets more accurate on power, ITL, capacity, energy and GPU selection, while calibrating the efficiency factors of GenZ leaves its energy error and its picks about where they were, because the error lies in its power model assumptions. 

\subsection{Limitations}
\label{subsec:discussion-limitations}
\paragraph{Hardware and software scope} WattGPU+ is trained on 8 NVIDIA GPUs, one inference engine (vLLM) and one engine configuration, with one LLM per GPU. A GPU unlike all the others in the training data is extrapolated less reliably: the largest errors come from the A100 and H200 at the request rates in Watt Counts and from the B200. With 8 GPUs, we report the empirical accuracy for unseen GPUs and LLMs rather than prediction intervals with a coverage guarantee, which would require many more GPUs. Adding more training data from other GPUs is straightforward using the Watt Counts benchmark~\cite{argerich2026watt} and is left for future work. Other vendors, multi-GPU deployments (tensor or pipeline parallelism) and engine features such as speculative decoding are not covered.

\paragraph{Workload} The predictors are trained on short prompts and outputs of at most 256 tokens. The workload adjustment~\ref{subsec:workload} carries power and ITL over to chat workloads with prompts and outputs several times longer, but it models only the KV-cache reads of decode steps, not prefills, so the energy per token of chat is underestimate, and the errors on reasoning workloads with outputs of thousands of tokens remain large (28.3--54.0\% for ITL in our tests). The service evaluation uses the arrival pattern of the Azure trace with the Watt Counts request sizes, for which measured power at every rate is available. Modeling prefill and decode phases separately, with one model for the time to first token and one for time per output token are natural next steps.

\paragraph{Load} The load tests cover 2 LLMs on 7 GPUs. Arrivals are assumed to be Poisson within each interval of the trace; bursty traffic within an interval raises the busy fraction compared to Poisson arrivals at the same mean rate. The service evaluation adjusts the number of GPUs to the load of each minute, without delay, and charges a pick that needs more GPUs than predicted for those GPUs; in a deployment, a service would be overloaded until they are added, so the predicted number of GPUs should be checked before relying on it. 
The height of the ITL curve is fitted on the load tests of 2 LLMs and evaluated on GPUs left out of the fit. The ITL curve may differ for other LLMs and engine configurations, and its one curve is challenged by the sharpest rises near capacity.

\textit{Energy scope.} The estimates in our work cover the GPU. CPU, memory, networking and idle servers add to the energy of a service, and the PUE covers only the facility overhead; embodied emissions are not included. Host power also affects the comparison between GPUs when they need a different number of servers: each GPU occupies a server slot that draws power whether or not requests arrive, so a pick of several small GPUs over a large one holds only while this overhead stays below the energy it saves. Operators who know the host power $h$ of their servers can add it to Equation~\eqref{eq:energy}, as $k_t\,(\bar{P}(\lambda_t/k_t) + h)\,\Delta$; picks with the same number of GPUs are unaffected. WattGPU+ provides one inventory item of an L.1801 assessment~\cite{itu-l1801}, for when measured data is not available; it does not replace the full assessment.

\paragraph{Dependence on TabPFN} The most accurate models rely on the pretrained weights of TabPFN-3.5, distributed under the license terms set by their authors; the XGBoost models are a fully open alternative. Other permissively licensed tabular foundation models such as TabICLv2~\cite{qu2026tabiclv2} and Kumo-Tabular~\cite{nvidia2026kumotabular} are further options worth exploring that we leave for future work.

\subsection{Future Work}
Validating the estimates against metered production services is the most important next step, followed by more GPUs (other vendors, latest generations), multi-GPU deployments and load tests of more LLMs. Separate models of the prefill and decode phases, trained on workloads with long contexts and outputs, would account for the energy of prefills and extend the predictions to reasoning models. Combining the estimates with time-varying carbon intensity would allow scheduling or placing services where and when their emissions are lowest.
\section{Conclusion}
\label{sec:conclusion}
Estimating the energy of an online LLM service today requires measuring every candidate GPU at the load of the service. We presented WattGPU+ to predict the power draw, latency, and serving capacity of LLM inference on GPUs that were never measured, using public specifications, at any request rate. We further turned these predictions into the energy and emissions of a service and a ranking of the GPUs to deploy the service. On 60 LLMs and 8 GPUs, it predicts the server power of unseen GPUs with a 15.4\% median error and their ITL with 7.9\%. 

Load tests show that the most energy-efficient GPU changes with the load. The load adjustment extends the predictions to rates up to 240 requests per second with a median error of 7.4\% for power, at most 13.3\% at any rate, and 11.9\% for ITL, against 36.5\% and 22.2\% for GenZ. No baseline is accurate across the whole range: the TDP is the better estimate of power while the GPU is busy but it is off by 155\% at the lowest rates, and a TDP scaled by a load factor is off by 38--49\% at every rate. With the workload adjustment, WattGPU+ predicts the energy per output token for a chat service on two GPUs of another benchmark, including the B200, with 12--31\% error, against 40--56\% for GenZ and 52--56\% for EcoLogits.

On services that follow a week of the Azure production traces, WattGPU+ estimates the weekly energy with an 11.0\% median error, about three times lower than any baseline, with TDP-based and per-token estimates having errors in opposite directions depending on the load. Its choice of GPU is 78\% the best pick under ITL limits of 10--40ms; GenZ~\cite{bambhaniya2024genz} given our batch estimate picks almost equally well (76\%) but exceeds the ITL SLA in 5.7\% of the time against our 0.5\%. With data from the target GPU, WattGPU+ reaches 2.5\% error for power under load and 3.4\% for weekly energy, and picks the best GPU for 86\% of the services with the SLA exceeded 2.1\% of the time, while calibrating GenZ on the same data leaves its energy error at 30--37\%.

Because the GPU idle power dominates lightly loaded services, predictions at the actual load of the service, such as the ones from WattGPU+, are what estimating and reducing its energy require. Models, data processing, and evaluation are open source, so our estimates can be validated against metered services and retrained as new measurements become available.

\section*{Data availability}
The code and data needed to reproduce all results of this paper are available at \url{https://github.com/maufadel/wattgpuplus}. They include the per-run measurements used for training and evaluation, of which the runs of 16-bit LLMs are derived from the Watt Counts benchmark~\cite{argerich2026watt} and the runs of quantized LLMs and the load tests are new measurements of this work.

\section*{Acknowledgments}
This work is partially supported by MICIU/AEI/10.13039/501100011033, FSE+, AEI and FEDER (EU) PID2024-157044OB-C33 (LIASON).

\section*{Use of Generative AI}
During the preparation of this manuscript, the authors used generative AI tools, to assist with language refinement and clarity. All AI-generated suggestions were carefully reviewed and edited by the authors, who take full responsibility for the accuracy, integrity, and originality of the published work.


\bibliographystyle{elsarticle-num}

\bibliography{cas-refs}
\end{document}